\documentclass[a4paper,12pt]{article} 
\usepackage{geometry,epsfig,subfigure}
\usepackage{amsmath}
\usepackage{svg}
\usepackage{amssymb,upgreek}
\usepackage{graphics,epsfig}
\usepackage{bigints} 
\usepackage{titlesec}
\usepackage[square,sort&compress,comma,numbers]{natbib}
\usepackage{color}
\usepackage{fancyhdr,url}   
\usepackage{setspace}  
\usepackage{multirow}   
\usepackage{rotating}    
\usepackage{colortbl}     
\usepackage{relsize} 
\usepackage{booktabs}
\usepackage{cancel}
\usepackage{enumerate}
\numberwithin{equation}{section}
\usepackage{soul} 
\usepackage{xcolor} 
\usepackage{pdflscape}
\usepackage{hyperref}
\usepackage[capitalise]{cleveref}
\usepackage{lineno}
\usepackage{graphicx}
\usepackage{calc}
\usepackage{float}
\usepackage{subcaption}
\usepackage{needspace}
\usepackage{nicematrix} 
\usepackage{booktabs}
\usepackage{xcolor}
\usepackage[normalem]{ulem}

\newlength{\depthofsumsign}
\graphicspath{{}}

\usepackage{amsthm}

\newcommand{\HRule}{\rule{0.9\linewidth}{0.2mm}}

\usepackage{nomencl}
\makenomenclature

\usepackage{etoolbox}
\renewcommand\nomgroup[1]{%
  \item[
  \ifstrequal{#1}{A}{\textit{Symbols}}{%
  \ifstrequal{#1}{B}{\textit{Greek symbols}}{%
  \ifstrequal{#1}{M}{\textit{Superscript}}{}%
  \ifstrequal{#1}{C}{\textit{Subscripts}}{}}}%
]}

\long\def\symbolfootnote[#1]#2{\begingroup \def\thefootnote{\fnsymbol{footnote}}\footnote[#1]{#2} \endgroup} 

\begin{document}
\renewcommand*{\thepage}{\arabic{page}}

\setstretch{1.3}

\begin{center}
\large

A Multidimensional Kinetic–Continuum Framework for Sessile-Droplet Evaporation with Interfacial Temperature Discontinuity

\normalsize
\vspace{0.2cm}

Aneeq Raheem$^{a}$, Osman Akdag$^{b}$, Yigit Akkus$^{a}$, Ali Sadaghiani$^{a}$ \symbolfootnote[1]{e-mail: \texttt{a.sadaghiani@bham.ac.uk}}\!\\
\smaller
\vspace{0.2cm}
$^a$SMaRT Research Group, Department of Mechanical Engineering, School of Engineering, University of Birmingham, Birmingham B15 2TT, United Kingdom\\
$^b$ASELSAN Inc., 06200, Ankara, Türkiye\\

\vspace{0.2cm}
\end{center}

\begin{center} \noindent \HRule \\ \end{center}
\vspace{-0.6cm}
\begin{abstract}

Despite extensive experimental and theoretical investigations, the sign and magnitude of the temperature discontinuity across evaporating liquid--vapor interfaces remain controversial, with both positive and negative temperature jumps reported in the literature. Conventional evaporation models typically determine the interfacial mass flux from kinetic theory but do not fully couple interfacial transport with continuum heat transfer in the adjacent liquid and vapor phases. In the present work, a kinetic--continuum framework derived from the Boltzmann transport equation is implemented in a multidimensional computational model of sessile-droplet evaporation in its own vapor. The framework couples the evaporation rate with interfacial mass and energy transport and the associated temperature, pressure, and density discontinuities. The simulations show that positive and negative temperature jumps arise from the competition between liquid-side and vapor-side heat supply to the evaporating interface and can coexist at different locations along the same droplet interface. Parametric studies further demonstrate that increasing substrate temperature promotes negative temperature jumps by strengthening liquid-side heating, whereas increasing far-field vapor temperature shifts the interface toward positive temperature jumps by enhancing vapor-side heat supply. Reduced-pressure conditions intensify evaporation and evaporative cooling, leading to increasingly negative temperature jumps. The results provide a mechanistic explanation for previously conflicting observations and demonstrate that interfacial temperature discontinuities are not intrinsic properties of the liquid--vapor interface, but emerge from the coupled effects of interfacial transport, evaporative cooling, and competing heat-supply pathways.

\end{abstract}
\vspace{0.2cm}

\begin{quotation}
\end{quotation}

\vspace{-0.4cm}
\begin{center}
\noindent \HRule \\
\end{center}

\section{Introduction}
\label{sec:intro}

Evaporation is a fundamental and pervasive phenomenon with numerous applications across many disciplines, including particle deposition~\cite{Coombs2024}, inkjet printing~\cite{Lohse2021}, surface coating~\cite{Berteloot2008}, and  biomedicine~\cite{Brutin2011}. Consequently, evaporation has been extensively studied in a variety of liquid configurations, among which sessile droplets have received particular attention owing to their practical relevance and well-defined liquid--solid--vapor interactions. A sessile droplet is a liquid droplet resting on a solid surface, whose shape is governed by the interplay of surface tension, wettability, and gravity. During evaporation, sessile droplets may follow constant-contact-radius, constant-contact-angle, or mixed (stick--slip) modes~\cite{Wells2018}. Droplet evaporation in ambient air has been extensively investigated~\cite{Xu2015, Mahmud2017, akkus2020theoretical, AKKUS2020}, where vapor diffusion is the dominant mode of mass transport. In contrast, when a droplet evaporates into its own vapor under reduced-pressure conditions, the evaporation process becomes governed primarily by kinetic theory~\cite{Shen2022}. Despite its importance to desalination~\cite{Alrowais2020}, passive two-phase heat spreaders~\cite{ranjan2011assessment}, space applications~\cite{Kumar2020}, spray cooling~\cite{Bhattacharya2009}, and flash-distillation systems~\cite{Bello2021}, evaporation of sessile droplets in their own vapors remains comparatively less explored.

Accurate prediction of evaporation rates remains one of the fundamental challenges in phase-change science. Numerous models have been developed to describe evaporation, ranging from continuum transport formulations to kinetic-theory-based approaches and, more recently, statistical rate theory (SRT)~\cite{Rahimi2005}. Among these, the Hertz--Knudsen relation~\cite{Hertz1882,Knudsen1915} and its subsequent modification by Schrage~\cite{Schrage1953} remain the most widely used models for evaporation governed by interfacial kinetics. These formulations relate the interfacial mass flux to the thermodynamic conditions on the liquid and vapor sides of the interface and introduce the mass accommodation coefficient (MAC), which represents the probability that vapor molecules striking the interface undergo phase change~\cite{Persad2016}. Despite its apparent simplicity, the determination of MAC remains highly controversial, with reported values spanning more than three orders of magnitude~\cite{Murray2021}. A common engineering practice is therefore to calibrate MAC against experimentally measured evaporation rates~\cite{Kazemi2023}. For example, Demirci et al.~\cite{Demirci2024} calibrated the evaporation coefficient by matching numerical predictions to the experimental measurements of Ye et al.~\cite{Ye2020}, whereas several other numerical studies adopted a constant value of the mass accommodation coefficient~\cite{Ye2022, Zhang2020}. The widespread use of calibrated or prescribed MAC values reflects the continuing uncertainty regarding the true interfacial transport characteristics governing evaporation. However, none of the existing approaches has yet fully resolved the discrepancies between theoretical predictions and experimental observations of evaporation under non-equilibrium conditions.

Despite the development of increasingly sophisticated evaporation models, the accurate description of interfacial transport remains a major challenge. During evaporation, the liquid--vapor interface is separated from the continuum vapor region by a thin non-equilibrium layer known as the Knudsen layer, whose thickness is typically of the order of a few molecular mean free paths. Kinetic theory indicates that the thermodynamic properties governing phase change should be evaluated at the vapor-side boundary of this layer rather than using bulk vapor properties directly. Nevertheless, many evaporation models employ bulk vapor conditions as a surrogate for the interfacial state, an approximation that can become inaccurate under non-equilibrium conditions. Kinetic theory further predicts that temperature, pressure, and density discontinuities may develop across the liquid--vapor interface owing to the finite rate of molecular transport within the Knudsen layer. Accurate characterization of these discontinuities is essential because they directly affect the predicted mass and energy transport rates. Among them, the interfacial temperature jump has attracted particular attention owing to its strong influence on evaporation kinetics and the considerable uncertainty associated with its measurement. Since the temperature discontinuity develops across only a few molecular layers, direct experimental measurements remain extremely challenging, and the interfacial temperature often has to be inferred from extrapolations of bulk-phase measurements~\cite{Marek2001a,Persad2016}.

The existence of interfacial thermodynamic discontinuities has been predicted by kinetic theory for several decades~\cite{Pao1971}. Nevertheless, their magnitude and even their sign remain subjects of debate. Early theoretical studies often assumed that the liquid and vapor temperatures were continuous across the interface~\cite{Plesset1952} or that any discontinuity was negligible for engineering applications~\cite{Rose1987}. In contrast, classical kinetic theory predicts that the vapor adjacent to an evaporating interface should be cooler than the liquid. Consistent with this prediction, Shankar and co-workers~\cite{Shankar1988,Shankar1990} experimentally reported negative temperature jumps for evaporating mercury, although the observed discontinuities for water and Freon-113 were negligible. More recently, Gatapova et al.~\cite{Gatapova2017a} demonstrated that the sign of the temperature jump may reverse depending on the evaporation rate and the thermal conditions in the adjacent liquid and gas phases under ambient conditions. Their measurements showed that the gas side can be either warmer or cooler than the liquid side, providing some of the earliest experimental evidence that the direction of the temperature discontinuity is not universal.

Contrary to the negative temperature jumps predicted by classical kinetic theory, several studies have reported the opposite trend, namely a vapor-side temperature exceeding the liquid-side temperature during evaporation. Ward and co-workers performed pioneering measurements of temperature discontinuities under vacuum conditions, where the enlarged Knudsen layer facilitated experimental observation of the interfacial region. In an evaporating water system, they reported a vapor-side temperature up to $7.8\,^{\circ}\mathrm{C}$ higher than the liquid-side temperature~\cite{Fang1999a}. Similar behavior was observed for octane and methylcyclohexane, with reported temperature jumps of up to $4.7\,^{\circ}\mathrm{C}$ and $5.7\,^{\circ}\mathrm{C}$, respectively~\cite{Fang1999}. Subsequent experiments further showed that the vapor side may remain warmer than the liquid side during both evaporation and condensation processes~\cite{Ward2001}. Using Ward’s experimental data, Bond and Struchtrup~\cite{Bond2004} proposed a modified kinetic formulation incorporating a velocity-dependent condensation coefficient and demonstrated that positive temperature jumps can arise under certain geometrical and transport conditions. Similarly, Badam et al.~\cite{Badam2007} reported positive temperature jumps of up to $15.7\,^{\circ}\mathrm{C}$ across evaporating water interfaces, while several subsequent studies also observed a warmer vapor side under evaporation-dominated conditions~\cite{Kazemi2017,Guo2020,Jafari2018}. Collectively, these observations challenged the conventional expectation of a universally cooler vapor side and highlighted the need for a more comprehensive description of interfacial transport under non-equilibrium conditions.

Subsequent experimental and numerical investigations further demonstrated that neither positive nor negative temperature jumps can be regarded as universal. Polikarpov et al.~\cite{POLIKARPOV2019449} compared numerical predictions obtained using a non-linear kinetic-theory-based formulation with experimental measurements reported by Badam et al.~\cite{Badam2007} and Kazemi et al.~\cite{Kazemi2017}. Although reasonable agreement was obtained for the measured temperature discontinuities, the predicted vapor-side temperatures remained lower than the liquid-side temperatures, highlighting the ongoing inconsistency between experiments and theory. Similarly, non-equilibrium molecular dynamics simulations performed by Rokoni and Sun~\cite{Rokoni2020} showed that the vapor side remains cooler than the liquid side during evaporation and warmer during condensation, in accordance with classical kinetic-theory predictions. In contrast, Zhu et al.~\cite{Zhu2009,Zhu2013} experimentally demonstrated that both positive and negative temperature jumps may occur depending on the imposed thermal conditions and liquid-layer thickness, while Duan and He~\cite{Duan2012} reported temperature discontinuities of up to $6.5\,^{\circ}\mathrm{C}$ under different heating configurations. Likewise, molecular dynamics simulations by Hołyst and Litniewski~\cite{Hoyst2008} revealed that the existence and magnitude of temperature discontinuities depend strongly on the liquid-to-vapor density ratio. Collectively, these studies indicate that the sign and magnitude of the temperature jump are not universal quantities, but instead depend on the underlying transport mechanisms governing energy exchange across the liquid--vapor interface.

To address these inconsistencies, Chen~\cite{Chen2022,Chen2024} developed a kinetic--continuum framework by deriving a set of interfacial transport relations from the Boltzmann transport equation and coupling them with the continuum heat and mass transfer equations in the adjacent liquid and vapor phases. In addition to the classical Hertz--Knudsen--Schrage relation for mass transfer, the framework introduces interfacial energy-transfer relations derived from the Boltzmann transport equation and couples them to the continuum heat-transfer equations in the liquid and vapor phases. As a result, the evaporation rate, together with the temperature, pressure, and density jumps, can be determined simultaneously as part of a coupled solution. More importantly, the analysis demonstrated that positive and negative temperature jumps arise from the competition between liquid-side and vapor-side heat supply to the interface. When heat supplied through the liquid phase is insufficient to sustain evaporation, vapor-side heating becomes significant and the vapor adjacent to the interface may become warmer than the liquid. Conversely, when liquid-side heat transport dominates, evaporation-induced cooling causes the vapor side to become colder than the liquid. This interpretation provides a physically consistent explanation for the seemingly contradictory experimental and numerical observations reported in the literature.

Although the kinetic--continuum framework proposed by Chen~\cite{Chen2022,Chen2024} provides a physically consistent description of interfacial non-equilibrium, its implementation within multidimensional CFD simulations of evaporating sessile droplets has not yet been reported. Furthermore, the influence of droplet geometry, thermocapillary flow, substrate heating, vapor-side thermal conditions, and reduced-pressure operation on the sign and magnitude of the temperature discontinuity remains largely unexplored.

To address these issues, the present work incorporates Chen's kinetic--continuum interfacial transport relations into an axisymmetric CFD framework for sessile-droplet evaporation in its own vapor. The numerical implementation is first verified against Chen's one-dimensional benchmark solution~\cite{Chen2024}. The model is then validated against the experimental measurements of Gatapova~\cite{Gatapova2024} through direct comparison of interfacial temperature discontinuities and evaporation mass flow rates. Subsequently, the mass accommodation coefficient is calibrated using the sessile-droplet evaporation experiments of Ye et al.~\cite{Ye2020}. Following verification, validation, and calibration, the framework is applied to experimentally relevant sessile-droplet configurations. A sensitivity analysis is performed to investigate the conditions leading to positive and negative temperature jumps, while multidimensional simulations are employed to examine the coupled evolution of interfacial transport, flow structures, evaporation behavior, and temperature discontinuities. Particular attention is given to the competing roles of liquid-side and vapor-side heat supply, as well as the effects of substrate temperature, far-field vapor temperature, and reduced-pressure conditions on the interfacial transport processes governing droplet evaporation. 

\section{Interfacial Transport Model and Numerical Implementation}
\label{sec:interfacial_transport_model}

The present work implements the kinetic--continuum framework recently proposed by Chen~\cite{Chen2022,Chen2024} within a multidimensional CFD environment for sessile-droplet evaporation in its own vapor. While the underlying interfacial transport relations have previously been derived and applied to one-dimensional transport problems~\cite{Chen2022,Chen2024}, their multidimensional implementation has not been reported to date. The present formulation incorporates these relations into a multidimensional finite-element framework to examine interfacial temperature discontinuities, evaporation behavior, and the coupled transport mechanisms governing sessile-droplet evaporation under reduced-pressure conditions.

\begin{figure} [h]
    \centering
    \includegraphics[width=0.8\linewidth]{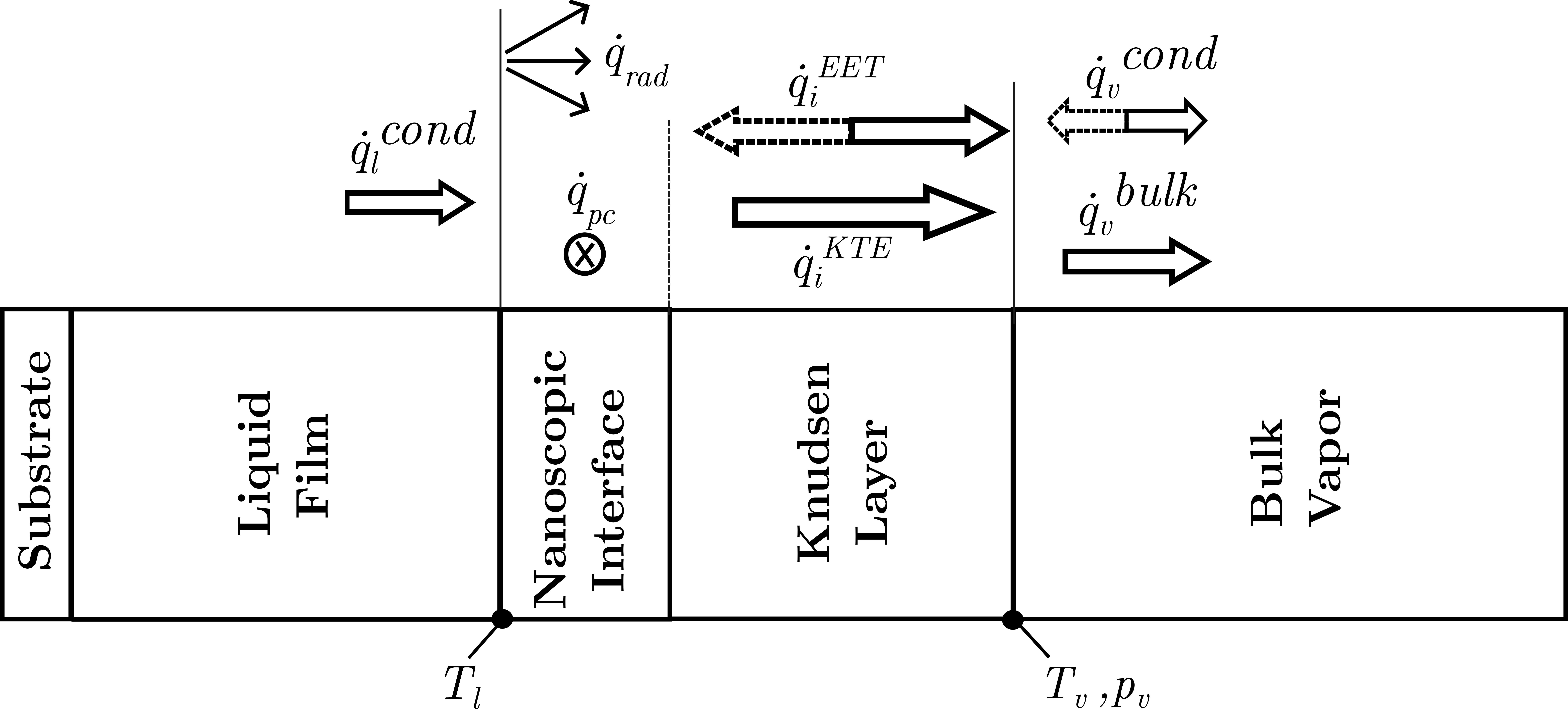}
    \caption{Schematic representation of the interfacial transport processes and associated energy-transfer pathways considered in the kinetic--continuum framework. The transport directions shown correspond to an evaporating-interface configuration and therefore define the positive sign convention adopted throughout the present work. Accordingly, $\dot q_l^{\mathrm{cond}}$, $\dot q_i^{\mathrm{KTE}}$, and $\dot q_v^{\mathrm{bulk}}$ are defined as positive when directed from the liquid toward the vapor phase, as occurs during evaporation, whereas $\dot q_i^{\mathrm{EET}}$ and $\dot q_v^{\mathrm{cond}}$ may occur in either direction depending on the local thermal conditions. The framework itself is applicable to both evaporation and condensation without any modification of the underlying formulation.}
    \label{fig:chen}
\end{figure}

Fig.~\ref{fig:chen} summarizes the interfacial transport processes and energy-transfer pathways considered in the present model. For clarity, Fig.~\ref{fig:chen} is illustrated for an evaporating-interface configuration and therefore depicts the positive directions of the heat and mass fluxes adopted throughout the present work. Accordingly, positive values of $\dot q_l^{\mathrm{cond}}$, $\dot q_i^{\mathrm{KTE}}$, and $\dot q_v^{\mathrm{bulk}}$ correspond to transport from the liquid toward the vapor phase. Negative values represent reversal of the corresponding transport direction. The governing equations, however, are not restricted to evaporation and remain equally applicable to condensation, which is represented through the corresponding sign of the calculated fluxes. The model resolves continuum transport in the liquid and vapor domains while imposing kinetic-theory-based interfacial boundary conditions at the liquid--vapor interface. These relations account for phase-change energy transfer, bulk vapor enthalpy transport, and energy exchange associated with interfacial temperature discontinuity. As a result, the phase-change rate and temperature jump are obtained as part of the coupled solution rather than prescribed 	\textit{a priori}. In contrast to classical implementations that employ bulk vapor properties directly in the Hertz--Knudsen--Schrage equation, the present formulation explicitly couples the continuum transport problem to the thermodynamic discontinuities that develop across the liquid--vapor interface under non-equilibrium conditions.

At the liquid--vapor interface, the interfacial transport model introduces a set of coupled relations governing mass transfer and energy transfer across the interface. The phase-change rate is determined from the Hertz--Knudsen--Schrage equation, while the liquid-side and vapor-side energy balances are linked through additional kinetic-theory-based transport terms accounting for molecular energy transport and interfacial non-equilibrium. Together, these relations provide the closure necessary to determine the phase-change rate and the temperature discontinuity simultaneously.

The interfacial transport processes illustrated in Fig.~\ref{fig:chen} are incorporated into the model through the liquid-side and vapor-side energy balances. The directions shown in the schematic define only the positive sign convention of the transport terms and do not restrict the formulation to evaporation. The liquid-side energy balance can be expressed as follows:

\begin{equation}
\label{1n}
\dot{q}_{l}^{cond} =
\dot{q}_{pc} + \dot{q}_{rad} + \dot{q}_i^{\mathrm{KTE}} + \dot{q}_i^{\mathrm{EET}},
\end{equation}
\addtocounter{equation}{-1}
\begin{subequations}

\begin{equation}
\label{1naa}
\dot{q}_{l}^{cond} = \mathbf{n}\cdot(-k_l\nabla T_l),
\end{equation}

\begin{equation}
\label{1na}
\dot{q}_{pc} = \dot{m}_{pc}^{''} u_{fg},
\end{equation}

\begin{equation}
\label{1nb}
\dot{q}_{rad} = \sigma \varepsilon \left( T_l^{4} - T_{surr}^{4}\right),
\end{equation}

\begin{equation} \label{1nc} \dot{q}_{i}^{\mathrm{KTE}} = \frac{2{R_u}T_l\dot{m}_{pc}^{''}}{M}, \end{equation}

\begin{equation} \label{1nd} \dot{q}_{i}^{\mathrm{EET}} = \frac{2\alpha}{2-\alpha} \frac{{R_u}}{M} \sqrt{\frac{2{R_u}}{\pi M}} \,\rho_v \sqrt{T_v}(T_l-T_v), \end{equation}

\end{subequations}

\noindent  where $\mathbf{n}$ is the unit normal vector directed from the liquid phase toward the vapor phase, $k_l$ is the liquid thermal conductivity (W\,m$^{-1}$\,K$^{-1}$), $T_l$ is the liquid-side interfacial temperature (K), $\dot{m}_{pc}^{''}$ is the phase-change mass flux (kg\,m$^{-2}$\,s$^{-1}$), $u_{fg}$ is the specific internal energy of vaporization (J\,kg$^{-1}$), $\sigma$ is the Stefan--Boltzmann constant ($5.67\times10^{-8}$ W\,m$^{-2}$\,K$^{-4}$), $T_{\mathrm{surr}}$ is the surrounding temperature (K), and $\varepsilon$ is the droplet surface emissivity, taken as 0.96(-)~\cite{tuckermann2005ir}. Furthermore, $\alpha$ denotes the mass accommodation coefficient (-), $R_u$ is the universal gas constant (8.314 J\,mol$^{-1}$\,K$^{-1}$), $M$ is the molar mass of the working fluid (kg\,mol$^{-1}$), $\rho_v$ is the vapor density adjacent to the interface (kg\,m$^{-3}$), and $T_v$ is the vapor-side interfacial temperature (K). The term $\dot{q}_{pc}$ denotes the internal-energy transport associated with phase change, $\dot{q}_{rad}$ represents radiative heat exchange between the droplet interface and the surroundings, $\dot{q}_{i}^{\mathrm{KTE}}$ corresponds to the kinetic-theory-based molecular enthalpy transport across the interface, and $\dot{q}_{i}^{\mathrm{EET}}$ accounts for the energy exchange arising from the temperature discontinuity between the liquid and vapor sides of the interface. All heat flux terms have units of W\,m$^{-2}$. Together, these terms describe the mechanisms through which energy is supplied to or extracted from the phase-changing interface.

Similarly, the energy balance on the vapor side of the interface can be expressed as follows:

\begin{equation} \label{10} \dot{q}_{v}^{cond} =  \dot{q}_{i}^{\mathrm{KTE}} + \dot{q}_{i}^{\mathrm{EET}} - \dot{q}_{v}^{\mathrm{bulk}}, \end{equation}
\addtocounter{equation}{-1}
\begin{subequations}

\begin{equation}
\label{1naa-v}
\dot{q}_{v}^{cond} = \mathbf{n}\cdot(-k_v\nabla T_v),
\end{equation}

\begin{equation}
\label{1oc}
\dot{q}_v^{\mathrm{bulk}}
= f \dot{m}_{pc}^{''} c_p T_v,
\end{equation}
\end{subequations}

\noindent  where $k_v$ is the vapor thermal conductivity (W\,m$^{-1}$\,K$^{-1}$) and $c_p$ is the specific heat capacity of the vapor (J\,kg$^{-1}$\,K$^{-1}$). The conductive heat flux at the vapor-side boundary of the Knudsen layer is represented by $\dot q_v^{\mathrm{cond}}$ (W\,m$^{-2}$). The first two terms on the right-hand side, $\dot q_i^{\mathrm{KTE}}$ and $\dot q_i^{\mathrm{EET}}$, are identical to those appearing in the liquid-side energy balance and represent molecular energy transport across the interface. The term $\dot q_v^{\mathrm{bulk}}$ (W\,m$^{-2}$) denotes the bulk-vapor enthalpy flux associated with phase-change mass transfer and is expressed as the product of the phase-change mass flux, vapor specific heat capacity, and vapor-side temperature. During evaporation, this term represents enthalpy transport away from the interface by the generated vapor, whereas during condensation its direction is automatically reversed through the sign of $\dot m_{pc}^{''}$. This term provides the coupling between the interfacial transport model and the continuum energy equation in the vapor domain. Together, these terms describe the mechanisms through which energy is transported from the interface into the vapor phase and ensure conservation of energy across the liquid--vapor interface. 

A correction factor, $f$, is introduced in Eq.~\ref{1oc} to account for the finite thickness of the Knudsen layer. Owing to the curvature of the evaporating interface, the effective surface area at the vapor-side edge of the Knudsen layer is larger than the geometric liquid--vapor interfacial area. The correction factor is applied to both the vapor-side velocity and the bulk-vapor enthalpy flux to account for the finite thickness of the Knudsen layer while ensuring consistent mass and energy transfer across the interface. Geometrically, it is defined as $f=h\,r_s[(h+l_{\mathrm{Kn}})(r_s+l_{\mathrm{Kn}})]^{-1}$, where $h$ is the droplet apex height (mm), $r_s$ is the radius of curvature of the spherical-cap droplet (mm), and $l_{\mathrm{Kn}}$ is the thickness of the non-equilibrium Knudsen layer (mm), calculated from the local vapor viscosity, saturation pressure, and interfacial temperature according to Eq.~\ref{eq:kn}. Additional details regarding the derivation and implementation of the area-correction factor are provided in Appendix~\ref{app:area_correction}.

The liquid-side and vapor-side energy balances are coupled through the phase-change mass flux. Consistent with the formulation developed by Chen~\cite{Chen2022}, the phase-change mass flux is evaluated using the classical Hertz--Knudsen--Schrage relation~\cite{Schrage1953}:

\begin{equation}
\label{1p} \dot{m}_{pc}^{''} = \frac{2\alpha}{2-\alpha} \sqrt{\frac{M}{2\pi {R_u}}} \left( \frac{p_s(T_l)}{\sqrt{T_l}} - \frac{p_v}{\sqrt{T_v}} \right),
\end{equation}

\noindent where $\alpha$, $M$, $R_u$, and $p_s(T_l)$ are the mass accommodation coefficient, molar mass, universal gas constant, and  saturation pressure at the liquid-side interfacial temperature, respectively. Although the present framework introduces additional interfacial transport relations for heat transfer and thermodynamic discontinuities, the resulting mass-flux expression remains identical to the classical Schrage equation. This observation indicates that the primary modification introduced by Chen's framework lies in the treatment of interfacial energy transport rather than in the prediction of mass transfer itself.

Evaluation of the interfacial transport relations requires the vapor density and the saturation pressure appearing in Eqs.~\ref{1nd} and \ref{1p}, respectively. The saturation pressure corresponding to the interfacial temperature is obtained from the Antoine equation~\cite{antoine1888tensions}:

\begin{equation}
\label{1q}
\log_{10}p_s=A-\frac{B}{T+C},
\end{equation}

\noindent where $A$, $B$, and $C$ are empirical coefficients. In Eq.~\ref{1q}, $T$ is expressed in $^\circ$C and $p_s$ is expressed in mmHg.  For water, the corresponding values are 8.05573, 1723.6425, and 233.08, respectively, and are valid over the temperature range from $0.01\,^\circ\mathrm{C}$ to $373.98\,^\circ\mathrm{C}$~\cite{yaws2015handbook}. The vapor density is subsequently determined from the ideal-gas relation:

\begin{equation} \label{1r} \rho_v=\frac{p_v}{{R_s}T_v}, \end{equation}

\noindent where $p_v$ and $T_v$ denote the pressure and temperature on the vapor side of the interface, respectively, while $R_s=461.5\,\mathrm{J\,kg^{-1}\,K^{-1}}$ is the specific gas constant of water vapor. Together, Eqs.~\ref{1n}--\ref{1r} define the interfacial transport model employed in the present study.

\subsection{Verification of the Interfacial Transport Model in the CFD Framework}

To verify the implementation of the interfacial transport model in the CFD framework, a one-dimensional evaporation problem previously reported by Chen~\cite{Chen2024} is reproduced. The configuration consists of a liquid water film and a vapor layer, each having a thickness of $10~\mu\mathrm{m}$. The temperatures at the liquid-side and vapor-side boundaries are prescribed as $40\,^\circ\mathrm{C}$ and $25\,^\circ\mathrm{C}$, respectively. Following the reference solution, the saturated-vapor case is considered and a mass accommodation coefficient of $\alpha=0.226$ is employed. The current simulations are performed by solving the full continuum governing equations in both the liquid and vapor domains, including the continuity, momentum, and energy equations. The kinetic-theory-based interfacial transport relations given by Eqs.~2.1 and 2.2 are imposed as interfacial heat-transfer boundary conditions on the liquid and vapor sides of the interface, respectively, to couple the continuum solution with the non-equilibrium transport occurring across the interface. The evaporation mass flux is determined using Eq.~2.3 and is subsequently used to define the interface slip velocity on the liquid side and the corresponding velocity-inlet boundary condition on the vapor side using the local interfacial densities, while preserving the tangential velocity component.

\begin{figure} [h]
    \centering
    \includegraphics[width=0.5\linewidth]{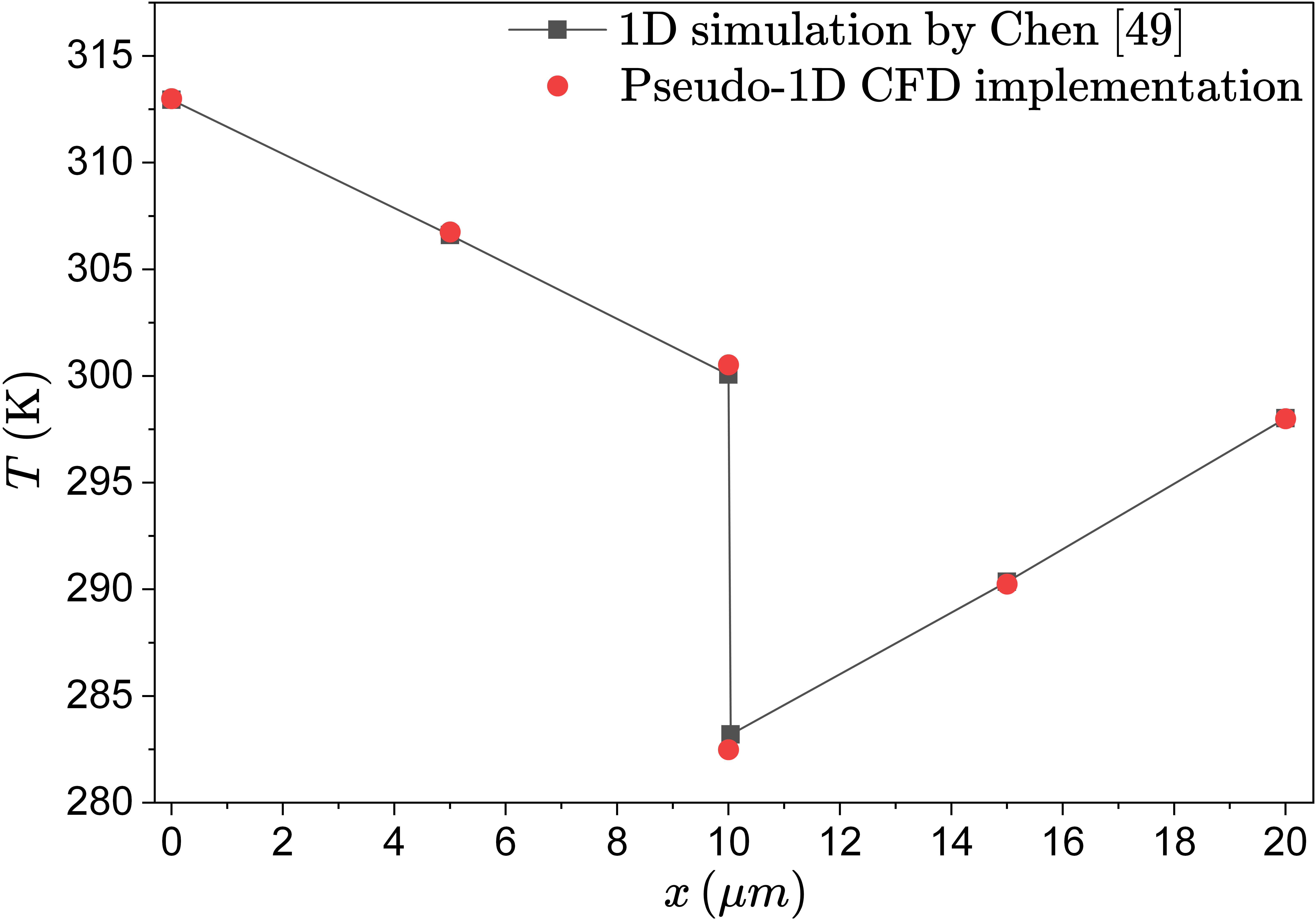}
    \caption{Comparison between the present CFD implementation and the reference one-dimensional solution for a liquid film and vapor layer, each having a thickness of $10~\mu\mathrm{m}$.}
    \label{fig:Fig-2}
\end{figure}

Figure~\ref{fig:Fig-2} compares the temperature distributions obtained from the present CFD implementation and the reference solution. Excellent agreement is observed throughout the computational domain, with deviations remaining below $1\,^\circ\mathrm{C}$. More importantly, the present model successfully reproduces the interfacial temperature discontinuity and the overall temperature profile predicted by the kinetic--continuum framework. The close agreement confirms the correct implementation of the interfacial transport relations and provides confidence in the subsequent multidimensional droplet simulations.

The results indicate that the vapor-side temperature remains lower than the liquid-side temperature, resulting in a negative interfacial temperature jump. This behavior reflects a regime in which the thermal resistance of the liquid layer is sufficiently small for heat supplied from the wall to sustain evaporation without a significant contribution from vapor-side heat transfer. Consequently, the temperature discontinuity is primarily governed by interfacial non-equilibrium effects and evaporative cooling. The successful reproduction of this behavior demonstrates that the implemented framework accurately captures the coupling between continuum heat transfer and interfacial transport phenomena. While the comparison with Chen~\cite{Chen2024}  verifies the numerical implementation of the interfacial transport model, additional validation against experimental measurements is provided in the following section.

 \subsection{Validation against Experimental Data} To further assess the interfacial transport framework against experimental measurements, the model is applied to the thin-liquid-film evaporation experiments reported by Gatapova~\cite{Gatapova2024}. The experiments provide measurements of both the evaporation rate and the interfacial temperature jump for a 1-mm-thick evaporating liquid film. In the present comparison, the experimentally measured evaporation rate is used to calibrate the mass accommodation coefficient for each operating condition, while the corresponding temperature jump remains an independent prediction of the coupled interfacial transport model. Two operating conditions from the experiments are considered, corresponding to liquid-side interfacial temperatures of $33.127\,^{\circ}\mathrm{C}$ and $24.676\,^{\circ}\mathrm{C}$. The calibrated mass accommodation coefficients lie in the range 0.015--0.02, which is comparable to the values employed in the droplet-evaporation simulations (Sec.~\ref{sec:baseline_calibration}). The corresponding experimental measurements and numerical predictions are summarized in Table~\ref{tab:GatapovaValidation}.
 \begin{table}[h] \centering \caption{Comparison of numerical predictions with the experimental measurements of Gatapova~\cite{Gatapova2024}. Temperature is reported in $^{\circ}$C and evaporation mass flow rate in kg\,s$^{-1}$.} \label{tab:GatapovaValidation} 
 \begin{tabular}{ccccc} \hline $T_l$ & $(T_v-T_l)|_{\rm Exp}$ & $(T_v-T_l)|_{\rm CFD}$ & $\dot m_{pc}\,|_{\rm Exp}$ & $\dot m_{pc}\,|_{\rm CFD}$ \\ \hline 33.127 & -0.337 & -0.326 & $8.59\times10^{-8}$ & $8.58\times10^{-8}$\\ 24.676 & -0.106 & -0.104 & $3.33\times10^{-8}$ & $3.37\times10^{-8}$\\ \hline \end{tabular} \end{table}

For the condition corresponding to a liquid-side interfacial temperature of $33.127\,^{\circ}\mathrm{C}$, calibration against the measured evaporation rate yields a numerical value of $8.58\times10^{-8}$~kg\,s$^{-1}$, compared with the experimental value of $8.59\times10^{-8}$~kg\,s$^{-1}$. Using the resulting calibrated mass accommodation coefficient, the model independently predicts a temperature jump of $-0.326\,^{\circ}\mathrm{C}$, compared with the experimentally measured value of $-0.337\,^{\circ}\mathrm{C}$, corresponding to a deviation of approximately 3.3\%. For $T_l=24.676\,^{\circ}\mathrm{C}$, the calibrated numerical evaporation rate is $3.37\times10^{-8}$~kg\,s$^{-1}$, compared with the measured value of $3.33\times10^{-8}$~kg\,s$^{-1}$. The corresponding independently predicted temperature jump is $-0.104\,^{\circ}\mathrm{C}$, compared with the experimental value of $-0.106\,^{\circ}\mathrm{C}$, giving a deviation of approximately 1.9\%. 

The close agreement between the independently predicted and experimentally measured temperature jumps provides experimental support for the interfacial energy-transfer formulation. In particular, although the evaporation rate is employed to calibrate the mass accommodation coefficient, the temperature discontinuity is not prescribed or used in the calibration and instead emerges from the coupled kinetic--continuum solution. This comparison therefore complements the benchmark verification against Chen~\cite{Chen2024} and provides independent evidence that the implemented framework captures the interfacial thermal non-equilibrium associated with evaporation.

\subsection{Sensitivity of Temperature-Jump Predictions}
\label{app:temperature_analysis}

 Before examining sessile-droplet evaporation, it is instructive to consider a simplified liquid-film configuration. The film geometry enables the influence of liquid-side heat supply on interfacial temperature-jump behavior to be isolated and systematically investigated without the additional complexities introduced by droplet curvature and spatially varying evaporation rates. In particular, variations in film thickness directly modify the thermal resistance between the heated substrate and the evaporating interface, providing a convenient framework for assessing how heat transport within the liquid affects the magnitude and sign of the temperature discontinuity. The physical insights obtained from this simplified analysis establish a foundation for interpreting the behavior of evaporating sessile droplets, where the local distance between the substrate and liquid--vapor interface varies spatially and gives rise to non-uniform heat-transfer conditions. 
 
 Having verified the numerical implementation of the interfacial transport model and validated its predictions against available experimental data, a series of simulations is performed to investigate the sensitivity of the predicted temperature discontinuity. The simulations employ a two-dimensional computational domain with a width of 1 mm, while the vapor-domain height is defined as 100 times the liquid film height.  Symmetry boundary conditions are imposed on the two lateral boundaries, while constant-temperature boundary conditions of $20~^\circ$C are prescribed at both the bottom liquid boundary and the top vapor boundary. The vapor pressure ratio is maintained at $\eta=0.9$. The liquid-film thickness is systematically varied, while all other operating conditions are kept constant. The vapor space is selected sufficiently large to eliminate the influence of the upper boundary on the interfacial transport processes. Owing to the large aspect ratio between the domain height and width, heat and mass transfer occur predominantly in the vertical direction, resulting in a pseudo-one-dimensional transport field.

The resulting temperature discontinuities are summarized in Table~\ref{tab:tempjump}. A clear transition from positive to negative temperature jumps is observed as the liquid-film thickness decreases. For thick liquid films ($h=10$--20 mm), the large liquid-film resistance restricts the heat supplied from the bottom wall to the evaporating interface. Under such conditions, vapor-side heat transfer contributes significantly to the interfacial energy balance, resulting in positive temperature jumps ranging from 0.09 to 0.20$\,^{\circ}$C, where the vapor side remains warmer than the liquid side.

\begin{table}[h] 
\centering 
\caption{Variation of temperature jump with film thickness.} \label{tab:tempjump} 
\begin{tabular}{cc} 
\hline \multicolumn{1}{c}{\begin{tabular}{@{}c@{}} 
Film thickness\\ 
$h$ (mm) 
\end{tabular}} 
& 
\multicolumn{1}{c}{\begin{tabular}{@{}c@{}} 
Temperature jump\\ 
$(T_v-T_l)$ ($\,^{\circ}$C) 
\end{tabular}} 
\\ 
\hline 
20 & 0.20 \\
15 & 0.18 \\ 
10 & 0.09 \\ 
5 & -0.14 \\ 
2 & -0.81 \\ 
1.6 & -1.07 \\ 
1.2 & -1.49 \\ 
0.8 & -2.29 \\  
0.4 & -4.31 \\ 
\hline 
\end{tabular} 
\end{table}

As the film thickness decreases, the liquid-film resistance is progressively reduced, allowing a larger fraction of the energy required for evaporation to be supplied directly from the wall through the liquid phase. Consequently, the relative contribution of vapor-side heat transfer diminishes and the temperature discontinuity reverses sign. The transition occurs between approximately 5 mm and 10 mm, where the temperature jump changes from a positive value of 0.09$\,^{\circ}$C to a negative value of $-0.14$$\,^{\circ}$C.

Further reductions in film thickness continue to decrease the liquid-film resistance and strengthen the thermal coupling between the wall and the interface. As a result, the liquid side increasingly dominates the interfacial energy supply, while the vapor adjacent to the interface experiences stronger cooling due to the continuous removal of high-energy molecules during evaporation. Consequently, the magnitude of the negative temperature jump increases from $-0.81$$\,^{\circ}$C at $h=2$\,mm to $-4.31$$\,^{\circ}$C at $h=0.4$\,mm.

Overall, the results demonstrate that the sign and magnitude of the temperature jump are not intrinsic properties of the interface alone. Instead, they emerge from the competition between liquid-side and vapor-side heat supply to the evaporating interface. A positive temperature jump is associated with large liquid-film resistance and significant vapor-side heat supply, whereas a negative temperature jump occurs when the liquid side becomes the dominant source of energy for evaporation. The sensitivity study further demonstrates that the predicted temperature discontinuity depends strongly on the relative contributions of these two heat-transfer pathways. In sessile droplets, however, the local film thickness, temperature distribution, and evaporation rate vary continuously along the liquid--vapor interface. Consequently, the mechanisms identified in the pseudo-one-dimensional analysis may coexist simultaneously at different locations of the same droplet. The following section investigates these effects using multidimensional CFD simulations of sessile-droplet evaporation in its own vapor.

\section{CFD Framework for Droplet Evaporation}
\label{sec:cfd_framework}

The interfacial transport model described in Sec.~\ref{sec:interfacial_transport_model} is next applied to the evaporation of sessile water droplets surrounded by their own vapor. The simulations are based on the experimental configuration reported by Ye et al.~\cite{Ye2018,Ye2020}. The objective is to investigate how interfacial transport phenomena, temperature discontinuities, and flow structures vary with droplet geometry under low-pressure conditions.

\subsection{Computational Domain}

\begin{figure} [h]
    \centering
    \includegraphics[width=0.7\linewidth]{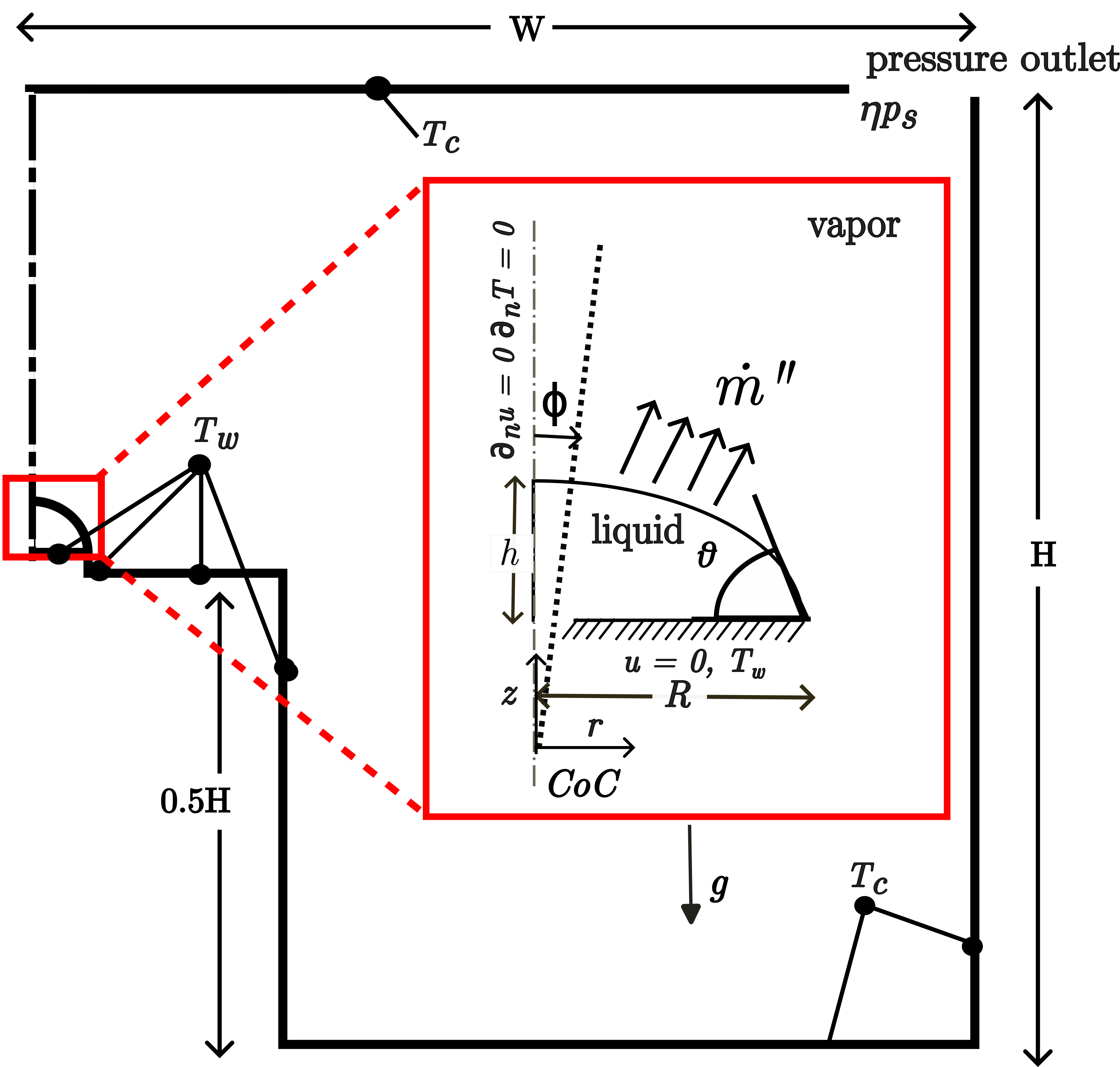}
   \caption{Axisymmetric computational domain and boundary conditions used in the droplet evaporation simulations. The droplet is placed on a two-stage substrate maintained at a constant temperature, $T_w$, and surrounded by a vapor chamber whose walls are maintained at a temperature, $T_c$. The outlet pressure is prescribed as $\eta p_{\mathrm{s}}$. The computational domain dimensions are $W=77.5\,\mathrm{mm}$ and $H=155\,\mathrm{mm}$. The geometric parameters defining the droplet shape are the contact radius, $R$, apex height, $h$, and contact angle, $\theta$, while $\phi$ denotes the polar angle measured from the droplet apex with respect to the center of curvature (CoC).}
    \label{fig:Fig-1}
\end{figure}

Figure~\ref{fig:Fig-1} illustrates the computational domain employed for the droplet evaporation simulations. A two-dimensional axisymmetric formulation is adopted to represent a sessile water droplet evaporating into its own vapor. The droplet remains pinned throughout the evaporation process, in which the contact radius remains fixed, while different apex heights and corresponding contact angles are considered as individual configurations to represent different stages of evaporation.

The geometric and operating parameters considered in the present study are summarized in Table~\ref{tab:parameters}. The contact radius is fixed at 2.5 mm, corresponding to the experimental configuration of Ye et al.~\cite{Ye2018,Ye2020}. Since the droplet radius remains below the capillary length of water ($\sim$2.7 mm), surface tension dominates over gravitational effects and the droplet retains a spherical-cap shape throughout the evaporation process. The experimentally measured substrate temperature, chamber temperature, pressure ratio, and droplet apex height (1.6--0.4 mm) are prescribed as simulation inputs to reproduce the experimental conditions. The variation in apex height represents different experimentally observed steady-state droplet configurations, whereas the internal flow field, temperature field, interfacial temperature jump, heat fluxes, and local evaporation mass-flux distributions are predicted by the numerical model.

\begin{table}[h!]
\centering
\caption{Geometric and operating parameters}
\label{tab:parameters}
\begin{tabular}{l c c}
\hline
\textbf{Parameter} &  & \textbf{Description} \\
\hline
Contact radius (mm) & $R$ & 2.5 \\ Apex height (mm) & $h$ & 1.6, 1.4, 1.2, 1.0, 0.8, 0.6, 0.4 \\ Pressure ratio $\left(p_{outlet}/p_s(T_w)\right)$ & $\eta$ & 0.9, 0.6 \\ Substrate temperature ($^\circ$C) & $T_w$ & 20, 25 \\ Chamber wall temperature ($^\circ$C) & $T_c$ & 26 \\
\hline
\end{tabular}
\end{table}

The droplet is placed on a heated substrate maintained at a constant temperature, while the surrounding vapor domain is bounded by walls having prescribed temperature and pressure conditions. The mass leaving the liquid--vapor interface is replenished through the narrow opening located beneath the substrate to maintain the prescribed droplet geometry during the simulations. The present simulations do not model the continuous temporal evolution of droplet shape during evaporation. Instead, a series of prescribed droplet geometries with different apex heights is considered, with each geometry representing an independent constant-fed steady-state case. For each geometry, transient calculations are performed to facilitate numerical convergence, and the results are extracted after the solution has become time-invariant. This approach enables the evaporation process to be analyzed at a fixed droplet geometry, thereby isolating the influence of interfacial transport phenomena without the additional complexity associated with the continuous deformation of the liquid--vapor interface.

\subsection{Governing Equations and Boundary Conditions}

A transient, two-dimensional, axisymmetric, weakly compressible formulation is employed to simulate evaporation of sessile water droplets in their own vapor. Continuity, momentum, and energy conservation equations are solved in both the liquid and vapor domains using the Finite-element solver of \textsc{Comsol Multiphysics} software~\cite{comsol63}, while the interfacial transport model presented in Sec.~\ref{sec:interfacial_transport_model} provides the coupling across the liquid--vapor interface. The governing equations are expressed as: \begin{equation} \frac{\partial \rho}{\partial t} + \nabla \cdot (\rho \mathbf{u}) = 0, \label{1a} \end{equation} \begin{equation} \rho \frac{\partial \mathbf{u}}{\partial t} + \rho (\mathbf{u}\cdot\nabla)\mathbf{u} = -\nabla p + \nabla\cdot\bar{\bar{\tau}} + \rho\mathbf{g}, \label{1b} \end{equation} \begin{equation} \rho c_p \frac{\partial T}{\partial t} + \rho c_p\, \mathbf{u}\cdot\nabla T = \nabla\cdot(k\nabla T) + \bar{\bar{\tau}}:\nabla\mathbf{u}, \label{1c} \end{equation} where $\rho$, $\mathbf{u}$, $p$, $T$, $k$, and $c_p$ denote density, velocity, pressure, temperature, thermal conductivity, and specific heat capacity, respectively. 
The symbol $\bar{\bar{\tau}}$ represents the deviatoric stress tensor, defined as: $\bar{\bar{\tau}} =\mu \left( \frac{\partial u_i}{\partial x_j} + \frac{\partial u_j}{\partial x_i} \right) - (2/3)\mu(\nabla\cdot\mathbf{u})\delta_{ij}$ , where $\mu$ is the dynamic viscosity and $\delta_{ij}$ is the Kronecker delta. The vector $\mathbf{g}$ denotes the gravitational acceleration. Temperature-dependent thermophysical properties of water and vapor are obtained from the \textsc{Comsol Multiphysics} material library and are used throughout the simulations.

Axisymmetric boundary conditions are imposed along the centerline of both the droplet and vapor domains. The substrate, including the sidewall of the pillar-like support, is maintained at a uniform temperature of $T_w$, while no-slip conditions are applied at all solid boundaries. The chamber walls are maintained at a constant temperature of $T_c$. The outlet port is prescribed as a pressure boundary, where the pressure is set to the experimentally imposed reduced pressure, $\eta p_{\mathrm{s}}$.

The liquid and vapor domains are coupled through the interfacial transport model described in Sec.~\ref{sec:interfacial_transport_model}. The evaporation mass flux obtained from the interfacial transport model determines the normal velocity components on the liquid and vapor sides of the interface:

\begin{subequations} 
\label{1f} \begin{equation} \left(\mathbf{u}_l-\mathbf{u}_s\right)\cdot \mathbf{n} = \frac{\dot{m}_{pc}^{''}}{\rho_l}, \label{1fa} \end{equation}
\begin{equation} \left(\mathbf{u}_v-\mathbf{u}_s\right)\cdot \mathbf{n} = f\frac{\dot{m}_{pc}^{''}}{\rho_v}, \label{1fb} \end{equation} \end{subequations}

\noindent where $\dot{m}_{pc}^{''}$, $\mathbf{u}_s$, and $f$ are the evaporation mass flux, the velocity of the receding interface, and the area correction factor (introduced in Eq.~\ref{1oc} and Appendix~\ref{app:area_correction}), respectively. For a constant-fed droplet, the liquid–vapor interface remains nearly stationary; hence, the interface recession velocity, $\mathbf{u}_s$, is neglected. The tangential velocity is assumed to be continuous across the liquid--vapor interface \cite{prosperetti1979boundary} and is obtained from the balance of tangential stresses acting on the interface. This stress balance represents the competition between thermocapillary forces generated by non-uniform interfacial temperature distributions and the viscous shear stresses imposed by the adjacent phases. The resulting condition is expressed as \begin{equation} \mathbf{n}\cdot\bar{\bar{\tau}}_{l}\cdot\mathbf{t} - \mathbf{n}\cdot\bar{\bar{\tau}}_{v}\cdot\mathbf{n} = \nabla_s \gamma \cdot \mathbf{t}, \label{1k} \end{equation}

\noindent where $\gamma$ is the surface tension, while $\mathbf{n}$ and $\mathbf{t}$ denote the unit normal and tangential vectors at the interface, respectively. The tangential stress balance accounts for the combined contributions of liquid-side and vapor-side viscous stresses together with the thermocapillary force arising from surface-tension gradients along the interface. Consequently, non-uniform interfacial temperature distributions generate Marangoni stresses that drive fluid motion parallel to the liquid--vapor interface. This mechanism couples the interfacial temperature field with the flow dynamics in both the liquid and vapor phases and plays an important role in determining the transport of heat and mass during droplet evaporation. The tangential vapor-side stress is very small and is therefore neglected. Finally, the boundary conditions applied to the liquid and vapor domains are summarized in Eqs.~\ref{liq_bc_a}--\ref{liq_bc_c} and Eqs.~\ref{vap_bc_a}--\ref{vap_bc_e}, respectively. 

%\Needspace{25\baselineskip}
\begin{subequations}
\begin{align}
\partial_{\phi}\mathbf{u} &= 0; \; \partial_{\phi}T = 0  \; \; \text{at } \phi = 0,
\label{liq_bc_a}
\\[1ex]
\mathbf{u} &= 0; \; T = T_w \; \; \text{on the substrate top wall,}
\label{liq_bc_b}
\\[1ex]
(\mathbf{u}-\mathbf{u}_s)\cdot\mathbf{n}
&= \dot{m}_{\mathrm{pc}}''/\rho_l, \; \mathbf{n}\cdot\bar{\bar{\tau}}_{l}\cdot\mathbf{t} = \nabla_s\gamma\cdot\mathbf{t}; \nonumber
\\
\dot{q}_{l}^{cond} &= \dot q_{pc} + \dot q_{rad} + \dot q_i^{\mathrm{KTE}} + \dot q_i^{\mathrm{EET}}  \; \;
\label{liq_bc_c}
\text{at liquid-vapor interface}. 
\end{align}
\end{subequations}
%\vspace{-1.0em}
\begin{subequations}
\begin{align}
\partial_{\phi}\mathbf{u} &= 0; \; \partial_{\phi}T = 0 \; \text{at } \phi = 0,
\label{vap_bc_a}
\\[1ex]
\mathbf{u} &= 0; \; T = T_w \; \; \text{on the substrate side wall},
\label{vap_bc_b}
\\[1ex]
\mathbf{u} &= 0; \; T = T_{c} \; \; \text{on the chamber walls},
\label{vap_bc_c}
\\[1ex]
(\mathbf{u}-\mathbf{u}_s)\cdot\mathbf{n} &=f \dot{m}_{\mathrm{pc}}''/\rho_v, \;  \mathbf{u_v}\cdot\mathbf{t} = \mathbf{u_l}\cdot\mathbf{t};
\nonumber
\\
\dot{q}_{v}^{cond} &= \dot q_i^{\mathrm{KTE}} + \dot q_i^{\mathrm{EET}} - \dot q_v^{\mathrm{bulk}}  \; \; \text{at liquid-vapor interface},
\label{vap_bc_d}
\\[1ex]
p&=\eta p_{\mathrm{s}} \; \; \text{at the outlet port.}
\label{vap_bc_e}
\end{align}
\end{subequations}

\subsection{Numerical Procedure}

The computational domain is discretized using an unstructured triangular mesh with local refinement in the vicinity of the liquid--vapor interface. Structured boundary-layer elements are employed on both sides of the interface to accurately resolve the steep temperature gradients associated with interfacial transport. The boundary-layer mesh originates from the liquid--vapor interface and extends into both phases with a first-layer thickness of $1~\mu\mathrm{m}$. The mesh is generated to maintain an average element quality greater than 0.9 throughout the computational domain. The governing equations in the liquid and vapor domains are solved simultaneously using a fully coupled formulation in \textsc{Comsol Multiphysics}. The liquid and vapor domains are coupled through the interfacial transport relations described in Sec.~2. Temporal discretization is performed using an implicit backward differentiation formula (BDF). Streamline diffusion stabilization is employed to improve numerical stability in regions exhibiting large velocity gradients. Linear and quadratic Lagrange shape functions are used for the discretization of the pressure and velocity fields, respectively. The resulting nonlinear system of equations is solved using a Newton--Raphson iteration procedure with Anderson acceleration to improve convergence. The Jacobian matrix is updated at every iteration step, while the linearized system is solved using the MUMPS sparse direct solver owing to its robustness and computational efficiency. A transient solution strategy is adopted with an initial time step of $10^{-8}\,\mathrm{s}$ to facilitate stable convergence. The time step is subsequently adjusted automatically by the solver according to the solution evolution. Convergence is assumed when the normalized residuals of all dependent variables fall below a tolerance level of $10^{-3}$.

\subsection{Mesh Independence Study}
\begin{figure}[h] 
\centering 
\includegraphics[width=0.5\linewidth]{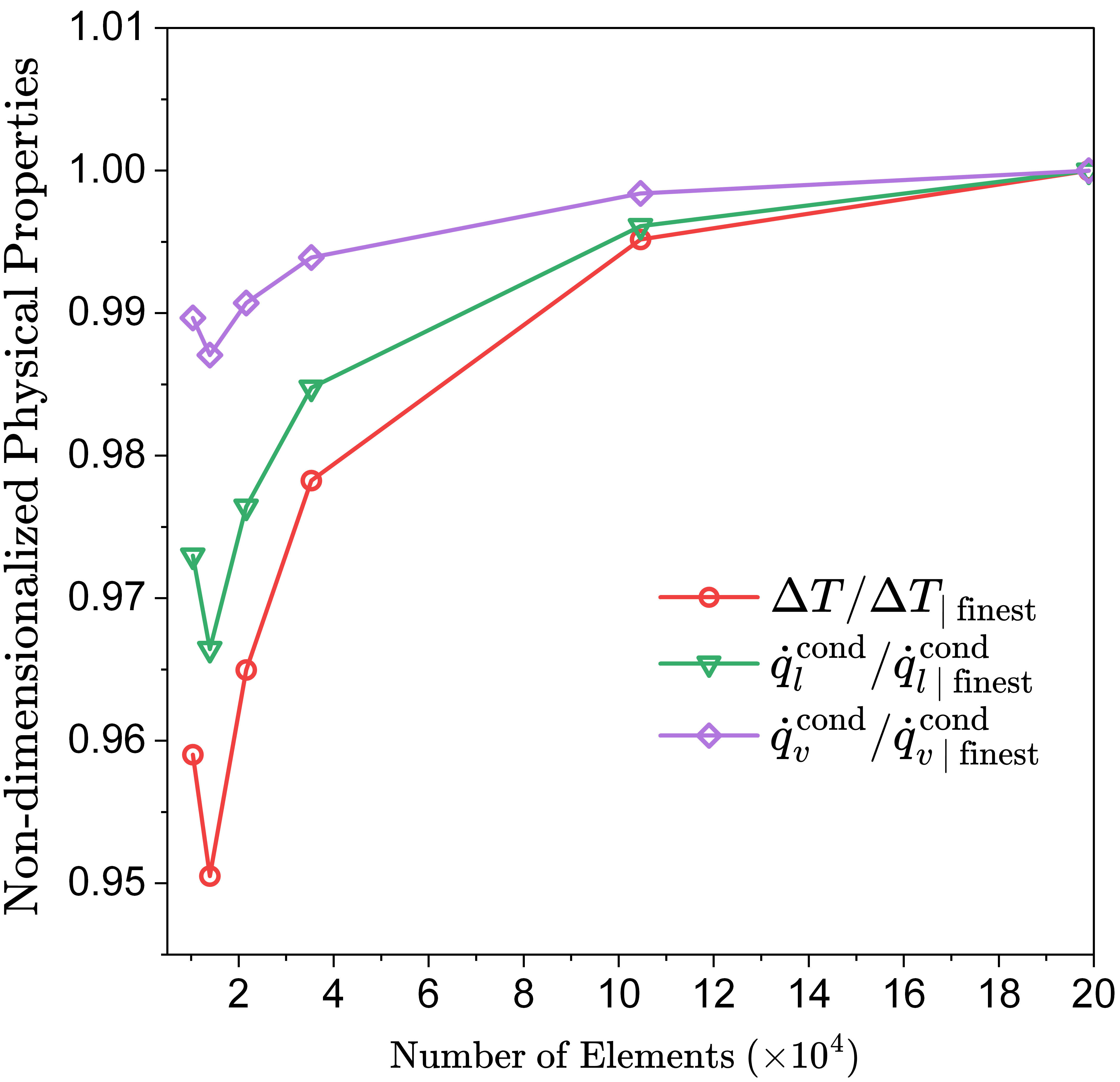} 
\caption{Mesh-independence study based on the liquid--vapor interfacial temperature difference ($\Delta T=T_v-T_l$), conductive heat transfer to the liquid side of the interface ($\dot{q}_{l}^{\mathrm{cond}}$), and conductive heat transfer from the vapor side of the interface ($\dot{q}_{v}^{\mathrm{cond}}$). All quantities are normalized by the corresponding values obtained using the finest mesh.}
\label{fig:mesh} \end{figure}

A mesh-independence study is performed to ensure that the numerical predictions are not affected by spatial discretization. Several meshes containing approximately $1\times10^4$ to $2\times10^5$ elements are considered. The liquid--vapor interfacial temperature difference ($\Delta T=T_v-T_l$), conductive heat transfer to the liquid side of the interface ($\dot{q}_{l}^{\mathrm{cond}}$), and conductive heat transfer from the vapor side of the interface ($\dot{q}_{v}^{\mathrm{cond}}$) are monitored and normalized by the corresponding values obtained using the finest mesh. These quantities are selected because they directly characterize the interfacial thermal transport processes governing liquid--vapor phase change. Figure~\ref{fig:mesh} presents the mesh-independence results. All monitored quantities gradually converge with increasing mesh resolution. The largest deviations are observed for the interfacial temperature difference on the coarsest meshes, while the conductive heat-transfer rates exhibit smaller variations. However, the differences decrease systematically as the mesh is refined, and all monitored quantities converge toward the finest-mesh solution. For the mesh containing approximately $1.04\times10^5$ elements, the deviations in all monitored quantities remain below 0.5\% relative to the finest-mesh solution. Further refinement produces only negligible changes in the predicted results, indicating that the solution is independent of spatial discretization. Consequently, a mesh consisting of approximately $1.04\times10^5$ elements is employed in all subsequent simulations, providing an appropriate compromise between computational cost and numerical accuracy.

\section{Results and Discussion}
The interfacial transport model developed in Sec.~\ref{sec:interfacial_transport_model} is next incorporated into the CFD framework described in Sec.~\ref{sec:cfd_framework} to simulate evaporation of sessile water droplets in their own vapor. The multidimensional simulations enable the coupled evolution of interfacial transport, temperature fields, and flow structures within both the liquid and vapor phases to be resolved simultaneously. The following sections first establish a baseline solution calibrated against experimentally measured evaporation rates and subsequently examine the influence of operating parameters on the predicted temperature jump, evaporation behavior, and transport mechanisms.

\subsection{Baseline Simulations Calibrated Against Experimentally Measured Evaporation Rates} \label{sec:baseline_calibration}
The experimentally measured evaporation rates reported by Ye et al.~\cite{Ye2018,Ye2020} are used to calibrate the mass accommodation coefficient (MAC), while the resulting flow field, temperature distribution, evaporation flux, and interfacial temperature discontinuity are obtained from the coupled CFD solution.

The calibration procedure is necessary because MAC is not prescribed by the kinetic--continuum framework and depends on the molecular exchange processes occurring at the liquid--vapor interface. In the present work, MAC is adjusted such that the predicted total evaporation rate matches the experimentally measured evaporation rate for each operating condition. This approach is consistent with the interpretation adopted in the interfacial transport model, where MAC represents an effective parameter accounting for the probability of phase-change events at the interface \cite{Akkus2021a}. The calibrated values of MAC are summarized in Table~\ref{tab:mac_apex}. 
\begin{table}[htbp] \centering \caption{Variation of MAC with apex height for different pressure ratios, $\eta$, and substrate temperatures, $T_w$.} \label{tab:mac_apex} \begin{tabular}{cccc} \hline \multirow{2}{*}{\textbf{Apex height (mm)}} & \multicolumn{3}{c}{\textbf{MAC}} \\ \cline{2-4} & $\eta=0.9,\;T_w=20\,^\circ\mathrm{C}$ & $\eta=0.9,\;T_w=25\,^\circ\mathrm{C}$ & $\eta=0.6,\;T_w=20\,^\circ\mathrm{C}$ \\ \hline 1.6 & 0.035 & 0.013 & 0.005 \\ 1.4 & 0.027 & 0.011 & 0.005 \\ 1.2 & 0.036 & 0.023 & 0.005 \\ 1.0 & 0.023 & 0.029 & 0.006 \\ 0.8 & 0.022 & 0.018 & 0.008 \\ 0.6 & 0.019 & 0.017 & 0.009 \\ 0.4 & 0.018 & 0.018 & 0.009 \\ \hline \end{tabular} \end{table}
The calibrated MAC values depend on both droplet geometry and operating conditions. For $\eta=0.6$, the calibrated values increase systematically as the droplet height decreases, whereas the $\eta=0.9$ cases exhibit greater scatter and a weaker dependence on droplet geometry. The lower-pressure cases are also characterized by consistently smaller MAC values. These observations indicate that a single constant value of MAC is insufficient to reproduce the experimentally measured evaporation rates over the entire parameter range considered. Therefore, the calibrated MAC values should be interpreted as effective parameters whose values depend on the operating conditions and degree of thermodynamic non-equilibrium rather than as universal material constants. This interpretation is consistent with previous evaporation studies, which have reported MAC values between approximately 0.01 and 0.04 for sessile droplets, free surfaces, and meniscus configurations under different operating conditions \cite{Ye2022, Zhang2020, Zhang2019a, Alty1935TheWater, Delaney1964TheIce, Pruger1940DieFlussigkeiten}. The calibrated values obtained in the present study remain within this reported range.

 The calibrated MAC values presented in Table~\ref{tab:mac_apex} are used to assess the dependence of MAC on droplet geometry and operating conditions. For the higher pressure-ratio cases ($\eta=0.9$), a root-mean-square (RMS) error analysis is performed across the complete range of experimentally investigated apex heights. The accommodation coefficient  $\alpha=0.022$ produces the minimum RMS error and successfully reproduces the experimentally measured evaporation-rate trend over the entire apex-height range, with the numerical predictions remaining within approximately $\pm10\%$ of the experimental data, as presented in Appendix~\ref{app:Ye-validation}. Consequently, $\mathrm{MAC}=0.022$ is adopted as the representative accommodation coefficient for the subsequent parametric studies involving substrate-temperature and vapor-temperature variations. This approach enables the influence of individual operating parameters to be isolated while maintaining a consistent interfacial kinetic description. To establish a reference framework for the discussion of interfacial transport mechanisms, flow structures, and temperature-jump behavior, the following analysis focuses on a representative baseline case. The effects of substrate temperature, chamber temperature and pressure ratio are examined separately in the subsequent sections.

\begin{figure}[h] \centering \includegraphics[width=0.7\linewidth]{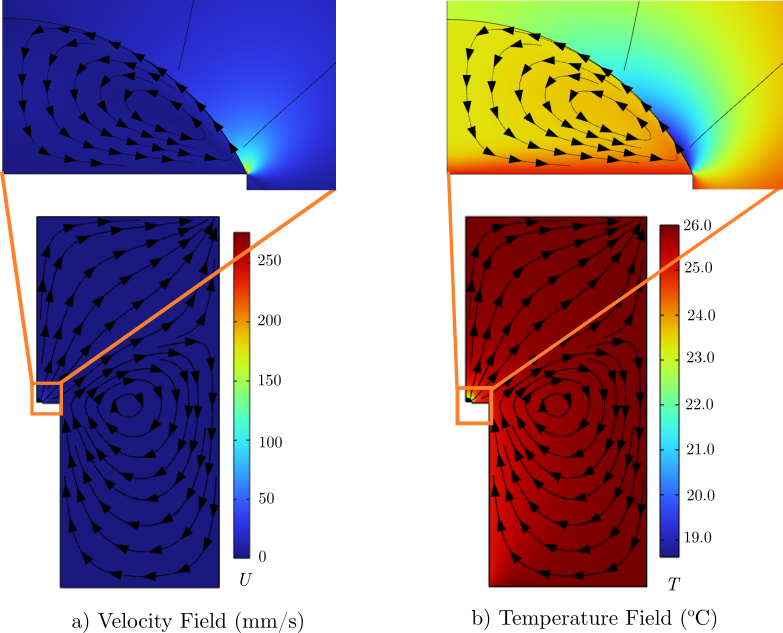} \caption{ Predicted flow and temperature fields in the entire computational domain for a representative baseline case at $T_w=25\,^\circ\mathrm{C}$, $\eta=0.9$ and $\mathrm{MAC}=0.022$. a) Velocity-magnitude contours with streamlines showing evaporation-induced vapor motion, thermocapillary circulation within the droplet, and the formation of a localized vapor jet near the contact-line region. b) Temperature contours with streamlines illustrating heat transfer from the heated substrate to the liquid--vapor interface and the associated evaporative cooling in the vapor phase. Insets provide enlarged views of the transport processes occurring within the droplet and near the liquid--vapor interface. The results are shown for the baseline droplet configuration with an apex height of 1.6$\,$mm.} \label{fig:far_field}
\end{figure}

Figure~\ref{fig:far_field} presents the predicted velocity and temperature fields for the baseline case. The baseline case corresponds to a substrate temperature of $25\,^{\circ}$C and a pressure ratio of $\eta=0.9$. The corresponding saturation pressure of water is approximately 3.17 kPa, while the chamber pressure is approximately 2.85 kPa.Two features of the baseline solution underpin the subsequent discussion. First, the localized vapor jet at the contact line is a direct signature of the strongly non-uniform evaporation flux, which peaks in this region. Second, the droplet interior is dominated by thermocapillary circulation, which, together with conduction, carries heat from the substrate to the interface; evaporative cooling then lowers the adjacent vapor temperature below the liquid-side temperature, producing a negative temperature jump that is strongest near the contact line. These results demonstrate the strong coupling between interfacial transport, heat transfer, and thermocapillary flow that governs droplet evaporation under reduced-pressure conditions.

\begin{figure}[h]
\centering
\includegraphics[width=1\linewidth]{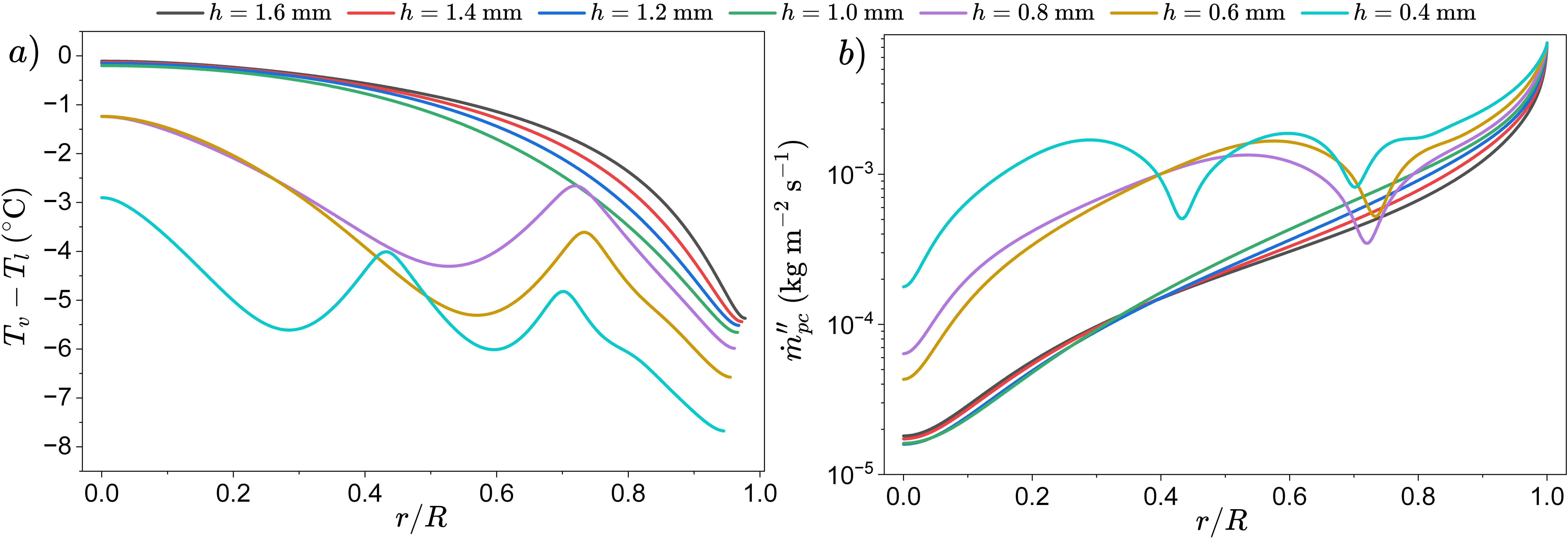}
\caption{Effect of droplet apex height on a) interfacial temperature jump, $(T_v-T_l)$, and b) local evaporation mass flux, $\dot m''_{pc}$, at $T_w=25\,^\circ\mathrm{C}$ and $\eta=0.9$.}
\label{fig:water}
\end{figure}

The interfacial temperature jumps and evaporation mass-flux distributions corresponding to the baseline case are shown in Fig.~\ref{fig:water}. The temperature jump is defined as $\Delta T=T_v-T_l$, where $T_l$ is the liquid-side interfacial temperature and $T_v$ is the vapor-side temperature immediately outside the liquid surface at the outer edge of the Knudsen layer. The effect of the Knudsen layer is incorporated through the interfacial transport formulation together with the area-correction methodology described in Appendix~\ref{app:area_correction}. For all droplet heights investigated, the vapor-side temperature remains lower than the liquid-side temperature, resulting in negative temperature jumps over the entire interface. For $h\geq1.0$~mm, both quantities vary smoothly and their magnitudes increase monotonically toward the contact line, where evaporative cooling is strongest.

As the droplet height decreases below approximately 1.0~mm, both distributions become increasingly non-uniform.  The locations of enhanced evaporation  coincide with regions of larger negative temperature jumps, confirming that the local jump tracks the local phase-change intensity. The increasingly complex spatial distributions are associated with the evolution of the interfacial temperature field, which modifies the thermocapillary flow structures within the droplet. For all apex heights, the evaporation mass flux reaches its maximum value near the contact line, consistent with the well-known diverging evaporation-rate behavior associated with the thinning liquid film in this region. Across the sequence of prescribed droplet geometries, decreasing apex height increases the concentration of evaporation near the contact line, enhances local interfacial cooling, and leads to progressively larger negative temperature jumps.

\begin{figure}[htbp]
\centering
\includegraphics[width=0.7\linewidth]{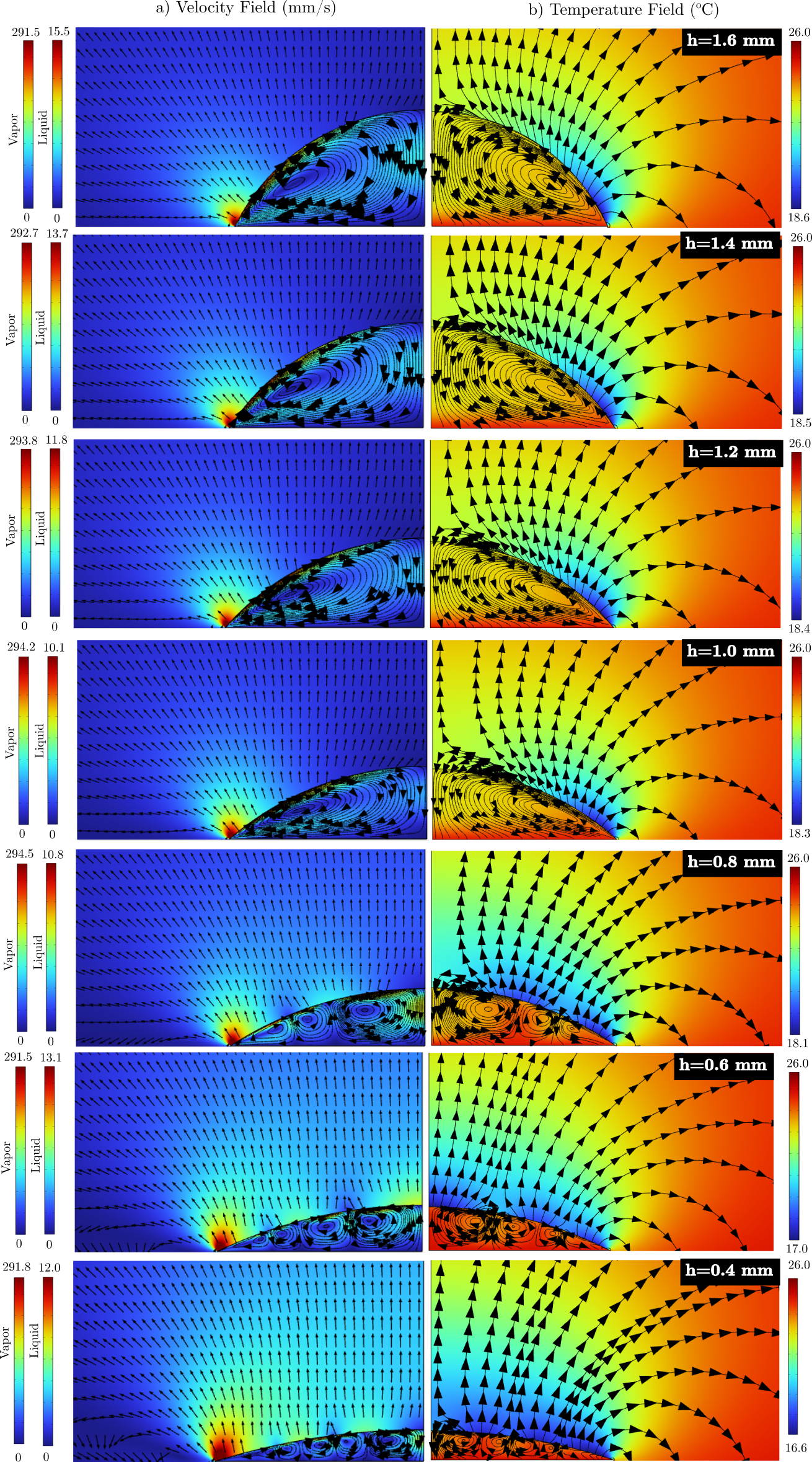}
\caption{Variation of the flow and temperature fields with droplet apex height at $T_w=25\,^{\circ}\mathrm{C}$ and $\eta=0.9$. a) Velocity-magnitude contours with streamlines showing the evaporation-induced vapor flow and the thermocapillary flow structure inside the droplet. b) Temperature contours with superimposed total energy-flux streamlines illustrating heat transport in both the liquid and vapor domains. The droplet apex height decreases from top to bottom, with the predicted flow structure changing from a single thermocapillary circulation cell to multiple Bénard--Marangoni convection cells.}
\label{fig:water_contour}
\end{figure}

The evolution of the flow and temperature fields with decreasing droplet height is illustrated in Fig.~\ref{fig:water_contour}. At larger apex heights, a single thermocapillary circulation cell occupies most of the liquid domain. The interfacial temperature decreases from the contact line toward the apex, generating a surface-tension gradient that drives liquid motion along the interface toward the apex, consistent with previous studies \cite{hu2005analysis,Akdag2021}. This behavior confirms that thermocapillary forces rather than buoyancy govern the internal flow dynamics.

As the prescribed apex height decreases from 1.6 mm to 0.4 mm, the predicted thermocapillary flow structure changes from a single primary circulation cell to multiple counter-rotating Bénard--Marangoni cells. This transition occurs between apex heights of approximately 1.0 and 0.8~mm and is consistent with previous numerical and experimental observations \cite{shi2017marangoni,Demirci2024}. For $h\leq0.8$~mm, the appearance of multicellular flow patterns coincides with multiple local extrema in the temperature-jump and evaporation-flux distributions of Fig.~\ref{fig:water}, accompanied by more complex heat-transfer pathways within the droplet.

The liquid temperature field remains closely coupled to variations in the flow structure, as shown in Fig.~\ref{fig:water_contour}b. For larger droplets, the energy-flux streamlines show a single route from the substrate to the interface through the dominant circulation cell, so that evaporation is sustained predominantly by substrate-side heat. In contrast, for the configurations exhibiting multicellular convection, alternating hot and cold regions develop within the liquid at the boundaries between adjacent convection cells, while the cooled vapor zone extends over a larger fraction of the interface. The energy-flux streamlines reveal that the multicellular flow pattern creates several parallel pathways for thermal transport between the substrate and the evaporating interface, thereby enhancing internal mixing and redistributing heat more effectively throughout the droplet.

The energy-flux streamlines also indicate that the direction of interfacial energy transport is not uniform along the interface. Near the contact-line region, where evaporation rates are highest, energy is transported from the interface into the vapor domain together with the generated vapor. Toward the apex, however, the local evaporation rate decreases substantially, reducing the bulk-vapor transport contribution. Consequently, the energy-transport pattern varies significantly along the interface, reflecting local variations in phase-change intensity. Although the liquid side remains the primary source of heat in the baseline case, the energy-flux streamlines indicate that different regions of the droplet can exhibit distinct interfacial transport characteristics as the relative contributions of liquid- and vapor-phase transport mechanisms vary spatially. These observations highlight the strongly non-uniform nature of the phase-change process, with regions of relatively strong evaporation coexisting with regions of weak evaporation along the same liquid--vapor interface, depending on the local thermal and transport conditions.

To quantify the relative importance of the individual transport mechanisms, the area-averaged interfacial heat flux components are summarized in Table~\ref{tab:heat_budget}. When the apex height is reduced from $h=1.6$ to 0.4~mm, the liquid-side thermal resistance decreases and $\overline{\dot q_l^{\mathrm{cond}}}$ increases from 2749 to 5607~W\,m$^{-2}$. A particularly pronounced increase is observed between $h=1.0$ and 0.8~mm, coinciding with the appearance of multicellular convection, with further increases occurring as the apex height is reduced. The phase-change heat flux remains the dominant contribution, accounting for approximately 84--85\% of $\overline{\dot q_l^{\,\mathrm{cond}}}$, whereas radiation ($|\overline{\dot q_{rad}}|\leq14$~W\,m$^{-2}$) is negligible.

\begin{table}[htbp] \centering \caption{Area-averaged interfacial heat flux components for the baseline case at $T_w=25\,^{\circ}\mathrm{C}$ and $\eta=0.9$. All fluxes are reported in W\,m$^{-2}$, and $h$ is given in mm. The liquid-side and vapor-side energy balances satisfy $\dot q_{l}^{\mathrm{cond}}=\dot q_{pc}+\dot q_{rad}+\dot q_{i}^{\mathrm{KTE}}+\dot q_{i}^{\mathrm{EET}}$ and $\dot q_{v}^{\mathrm{cond}}=\dot q_{i}^{\mathrm{KTE}}+\dot q_{i}^{\mathrm{EET}}-\dot q_{v}^{\mathrm{bulk}}$, respectively.} \label{tab:heat_budget} \begin{tabular}{cccccccc} \toprule $h$ & $\overline{\dot q_{l}^{\mathrm{cond}}}$ & $\overline{\dot q_{pc}}$ & $\overline{\dot q_{rad}}$ & $\overline{\dot q_{i}^{\mathrm{KTE}}}$ & $\overline{\dot q_{i}^{\mathrm{EET}}}$ & $\overline{\dot q_{v}^{\mathrm{bulk}}}$ & $\overline{\dot q_{v}^{\mathrm{cond}}}$ \\ \midrule 1.6 & 2749 & 2329 & -14 & 277 & 157 & 561 & -127 \\ 1.4 & 2881 & 2440 & -14 & 290 & 164 & 587 & -132 \\ 1.2 & 3016 & 2553 & -14 & 304 & 173 & 614 & -137 \\ 1.0 & 3182 & 2692 & -14 & 320 & 183 & 646 & -142 \\ 0.8 & 4058 & 3410 & -13 & 406 & 256 & 816 & -155 \\ 0.6 & 4654 & 3902 & -13 & 464 & 300 & 930 & -165 \\ 0.4 & 5607 & 4687 & -12 & 558 & 374 & 1108 & -177 \\ \bottomrule \end{tabular} \end{table}

The KTE and EET terms grow with the evaporation rate, with KTE consistently the larger of the two. Importantly, $\overline{\dot q_i^{\mathrm{EET}}}$ remains positive for all apex heights considered. Since the EET term is directly proportional to $(T_l-T_v)$, its positive value indicates that the liquid-side interfacial temperature exceeds the vapor-side interfacial temperature for all droplet geometries, confirming quantitatively that the baseline simulations remain in a regime where evaporation is predominantly sustained by heat supplied from the liquid side. Nevertheless, Table~\ref{tab:heat_budget} represents interface-averaged values and therefore masks the strong spatial variations observed in Fig.~\ref{fig:water_contour}.

Overall, the combined results of Figs.~\ref{fig:water}, \ref{fig:water_contour}, and Table~\ref{tab:heat_budget} demonstrate that the temperature jump is governed by the interplay between interfacial transport, thermocapillary flow, and spatially varying heat-supply pathways. Although the baseline case is characterized by a globally negative temperature jump, the local balance between liquid-side and vapor-side heat supply varies substantially along the interface and changes across the sequence of prescribed droplet geometries considered in this study.  To further elucidate the influence of the governing parameters under conditions that support a broader range of interfacial transport behaviors, the following parametric studies focus on a larger hemispherical droplet~(Secs.~\ref{sec:Substrate Temperature} and \ref{sec:PressureRatio}).

\subsection[Competition between Liquid-Side and Vapor-Side Heating: Effects of Substrate and Far-Field Vapor Temperature] {Competition between Liquid-Side and Vapor-Side Heating: Effects of Substrate and Far-Field Vapor Temperature}
\label{sec:Substrate Temperature}
\begin{figure} [h]
\centering
\includegraphics[width=1\linewidth]{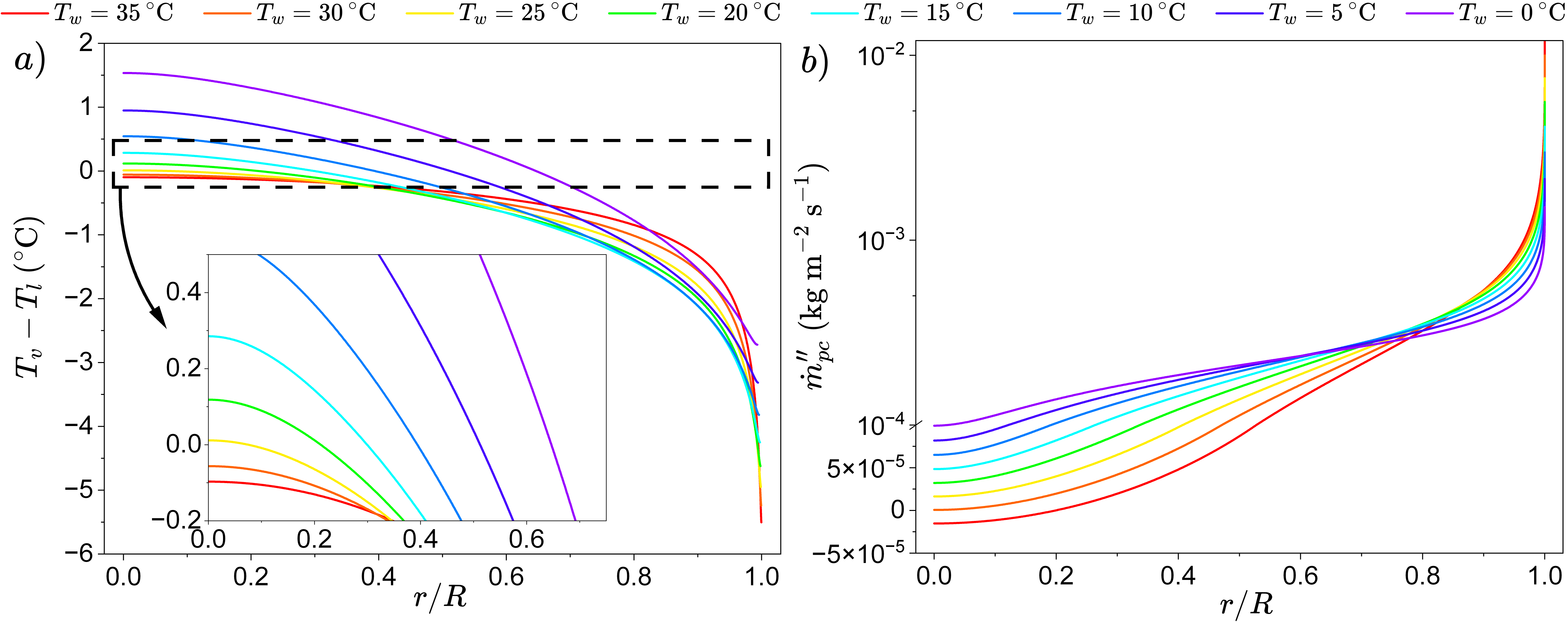}
\caption{Effect of substrate temperature on a) interfacial temperature jump, $(T_v-T_l)$, and b) local evaporation mass flux, $\dot m_{pc}^{''}$, for a hemispherical droplet with contact radius 2.5~mm at $\eta=0.9$, $T_c=26\,^\circ\mathrm{C}$, and $\mathrm{MAC}=0.022$. A broken vertical axis is employed in b), with a linear scale below $\dot m_{pc}^{''}=10^{-4}\,\mathrm{kg\,m^{-2}\,s^{-1}}$ and a logarithmic scale above this value.}
\label{fig:Tw}
\end{figure}

\begin{figure} [H]
\centering
\includegraphics[width=1\linewidth]{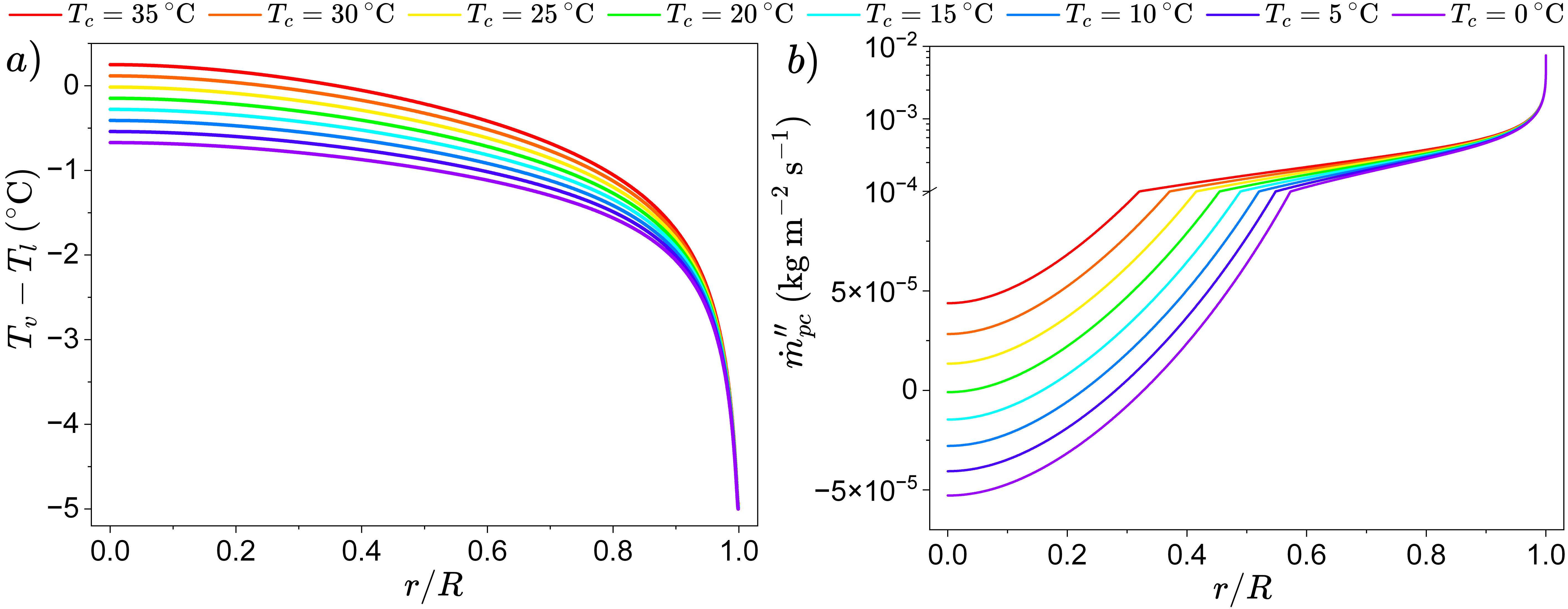}
\caption{Effect of far-field vapor temperature on a) interfacial temperature jump, $(T_v-T_l)$, and b) local evaporation mass flux, $\dot m_{pc}^{''}$, for a hemispherical droplet with contact radius 2.5~mm at $\eta=0.9$, $T_w=25\,^\circ\mathrm{C}$, and $\mathrm{MAC}=0.022$. In b), a broken vertical axis is employed, with a linear scale below $\dot m_{pc}^{''}=10^{-4}\,\mathrm{kg\,m^{-2}\,s^{-1}}$ and a logarithmic scale above this value.}
\label{fig:Tv}
\end{figure}

Substrate temperature and far-field vapor temperature act on opposite sides of the interfacial energy balance: increasing $T_w$ strengthens the liquid-side heat supply, whereas increasing $T_c$ strengthens the vapor-side heat supply. Their effects are therefore discussed together for the same hemispherical droplet (contact radius 2.5~mm, $\eta=0.9$, $\mathrm{MAC}=0.022$), with $T_w$ ranging from 0 to $35\,^\circ\mathrm{C}$ at $T_c=26\,^\circ\mathrm{C}$ (Fig.~\ref{fig:Tw}), and $T_c$ ranging from 0 to $35\,^\circ\mathrm{C}$ at $T_w=25\,^\circ\mathrm{C}$ (Fig.~\ref{fig:Tv}).

As shown in Fig.~\ref{fig:Tw}a, the temperature jump decreases monotonically with increasing substrate temperature. At $T_w=0\,^\circ\mathrm{C}$, the temperature jump remains positive over most of the interface, but a localized negative-temperature-jump region persists near the contact line, where intensified evaporation and the associated interfacial cooling overcome the vapor-side heat supply. As the substrate temperature increases, the positive-temperature-jump region progressively shrinks toward the apex and vanishes between $T_w=20$ and $30\,^\circ\mathrm{C}$, closer to $25\,^\circ\mathrm{C}$. Increasing $T_c$ produces the mirror-image response (Fig.~\ref{fig:Tv}a): the temperature jump rises over the entire interface and becomes slightly positive near the apex at $T_c=35\,^\circ\mathrm{C}$. In both sweeps the response is strongly non-uniform. The apex, where local evaporation is weakest, is the region most sensitive to either heat-supply pathway, whereas near the contact line intense evaporative cooling keeps the temperature jump negative for every $T_w$ and $T_c$ considered, with the corresponding curves converging there. In terms of the film analysis of Sec.~\ref{app:temperature_analysis}, the droplet behaves locally like a thick film near the apex, where vapor-side heating can dominate, and like a thin film near the contact line, where liquid-side heating dominates.

The corresponding evaporation mass-flux distributions are shown in Fig.~\ref{fig:Tw}b. Increasing the substrate temperature substantially enhances the evaporation rate near the contact line. At the same time, negative mass fluxes develop near the droplet apex for $T_w=30\,^\circ\mathrm{C}$ and $35\,^\circ\mathrm{C}$, indicating localized condensation. Localized apex condensation also occurs in the $T_c$ sweep, but at the opposite end of the range, i.e., at low $T_c$, and it vanishes as $T_c$ increases (Fig.~\ref{fig:Tv}b), while the flux near the contact line remains almost unaffected by $T_c$.

Condensation near the apex may seem counterintuitive since increasing substrate temperature generally enhances evaporation.  As the substrate temperature increases, evaporation intensifies primarily near the contact-line region and generates a larger vapor production rate. In contrast, the apex region remains characterized by relatively weak evaporation and low vapor velocities owing to the symmetry boundary condition and the associated reduction in local mass transport. Consequently, vapor is not transported away from the apex region as effectively as it is elsewhere along the interface, leading to local vapor accumulation that grows with $T_w$. As a result, the local vapor density near the apex eventually exceeds the saturation density corresponding to the local interfacial temperature, creating a supersaturated vapor region and initiating condensation. Therefore, increasing the substrate temperature not only increases the overall evaporation rate but also enhances the spatial non-uniformity of phase change, concentrating evaporation near the contact-line region while promoting localized condensation near the apex. 

 The area-averaged heat flux budgets (Tables~\ref{tab:Tw_budget} and \ref{tab:Tv_budget}, Appendix~\ref{app:heat_budgets}) confirm that the two parameters act on separate pathways. Increasing $T_w$ from 0 to 35$~^\circ$C raises $\overline{\dot q_l^{\,\mathrm{cond}}}$ from 980 to 2665~W\,m$^{-2}$, while $\overline{\dot q_v^{\,\mathrm{cond}}}$ remains between $-90$ and $-101$~W\,m$^{-2}$. Increasing $T_c$ over the same range leaves $\overline{\dot q_l^{\,\mathrm{cond}}}$ essentially fixed (2132--2139~W\,m$^{-2}$), while $|\overline{\dot q_v^{\,\mathrm{cond}}}|$ increases from 63 to 115~W\,m$^{-2}$. Correspondingly, $\overline{\dot q_i^{\mathrm{EET}}}$, which scales with $(T_l-T_v)$, increases from 14 to 184~W\,m$^{-2}$ with $T_w$ but decreases from 142 to 114~W\,m$^{-2}$ with $T_c$, reflecting the opposite shifts of the temperature jump. The sensitivity of the predicted temperature-jump distributions to the selected accommodation coefficient is also examined. The results, presented in Appendix~\ref{app:sensitivity-MAC}, show that variations in MAC primarily affect the magnitude of the temperature jump, while the occurrence of temperature-jump reversal and the underlying physical trends remain unchanged. These results indicate that the principal conclusions regarding the coexistence of positive and negative temperature jumps and the competition between liquid-side and vapor-side heat supply are robust with respect to the selected accommodation coefficient.A detailed decomposition of the local heat flux contributions for the substrate-temperature cases of $T_w=30^\circ$C and $T_w=5^\circ$C is provided in Appendix~\ref{app:heat_flux}.

\subsection{Effect of Reduced-Pressure Conditions}
\label{sec:PressureRatio}

\begin{figure}[htbp] \centering \includegraphics[width=1\linewidth]{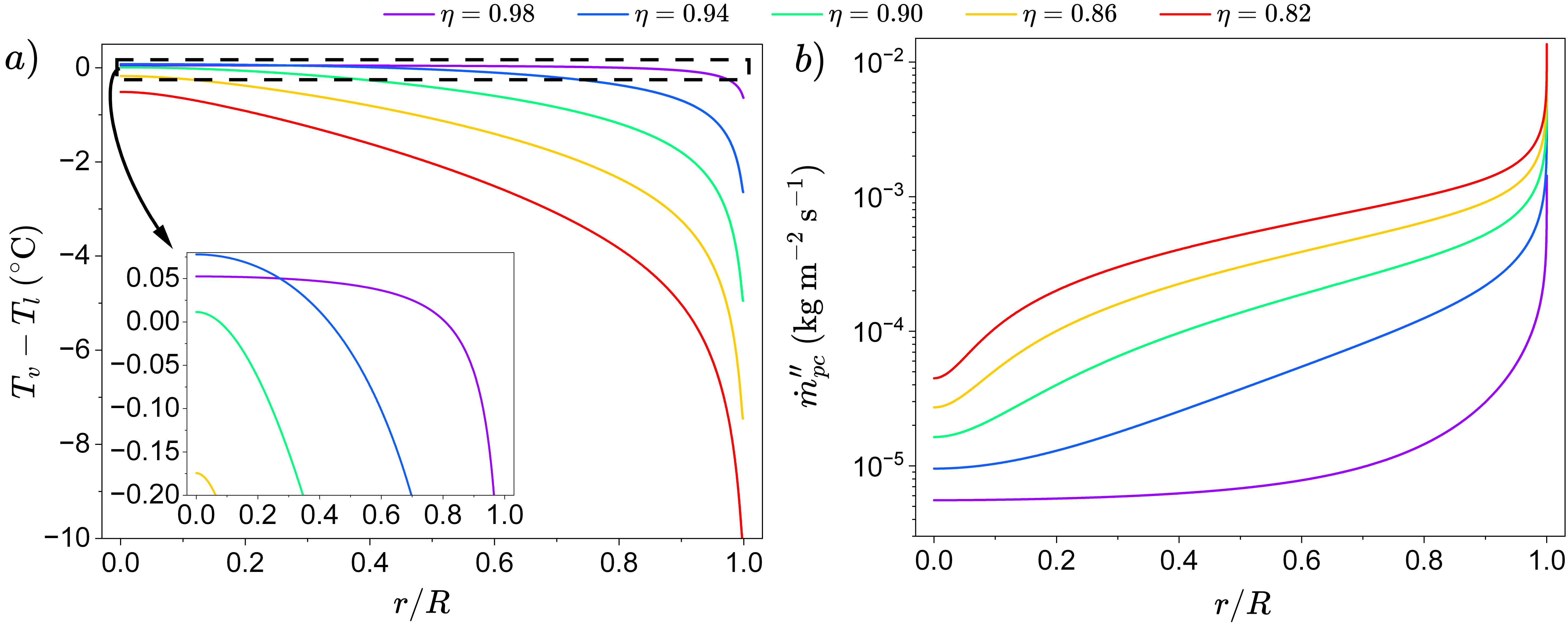} \caption{Effect of reduced-pressure conditions on a) interfacial temperature jump, $(T_v-T_l)$, and b) local evaporation mass flux, $\dot m_{pc}^{''}$, for a hemispherical droplet with contact radius 2.5~mm at $T_w=25\,^\circ\mathrm{C}$, $T_c=26\,^\circ\mathrm{C}$, and $\mathrm{MAC}=0.022$.} \label{fig:etta} \end{figure}

The pressure ratio directly controls the degree of vapor under-saturation and therefore the evaporation driving force. Whereas substrate temperature and far-field vapor temperature primarily modify the liquid-side and vapor-side heat supply, respectively, reduced-pressure conditions affect the interfacial energy balance indirectly through changes in evaporation intensity and evaporative cooling. Consequently, variations in pressure ratio can have a profound effect on both the sign and magnitude of the temperature jump. Figure~\ref{fig:etta} illustrates the influence of reduced-pressure conditions on the interfacial temperature jump and evaporation mass-flux distribution for a hemispherical droplet at $T_w=25\,^\circ\mathrm{C}$, $T_c=26\,^\circ\mathrm{C}$, and $\mathrm{MAC}=0.022$.

As shown in Fig.~\ref{fig:etta}a, the temperature jump becomes progressively more negative as the pressure ratio decreases. For pressure ratios close to saturation, the temperature jump remains close to zero over a large portion of the interface and becomes slightly positive near the apex region. The inset reveals that a transition from positive to negative temperature jumps occurs between $\eta=0.90$ and $\eta=0.86$.  At $\eta=0.82$, the temperature jump approaches $10\,^\circ\mathrm{C}$ near the contact-line region. Near saturation, evaporation is weak enough for vapor-side heating to exceed liquid-side heating locally at the apex, producing the small positive jump. Lowering $\eta$ intensifies evaporation over the entire interface, and the associated evaporative cooling lowers $T_v$ relative to $T_l$, eliminating the positive-temperature-jump region.

The corresponding evaporation mass-flux distributions are shown in Fig.~\ref{fig:etta}b. Unlike $T_w$ and $T_c$, which mainly redistribute phase change between the apex and the contact line, the pressure ratio strongly affects the evaporation rate over the entire interface: as $\eta$ decreases from 0.98 to 0.82, the flux increases by more than an order of magnitude throughout most of the droplet surface. No condensation region develops because reducing the pressure ratio decreases the local vapor density and continuously strengthens the thermodynamic driving force for evaporation.

 The heat flux budgets in Table~\ref{tab:eta_budget} in Appendix~\ref{app:heat_budgets} show that lowering $\eta$ from 0.98 to 0.82 increases the vapor-side conductive contribution, $|\overline{\dot q_v^{\,\mathrm{cond}}}|$, from 16 to 197~W\,m$^{-2}$ (a factor of about 12), but the liquid-side conductive flux grows considerably faster, from 218 to 4876~W\,m$^{-2}$ (approximately 22-fold). Pressure reduction therefore strengthens both heat-supply pathways but shifts the balance decisively toward the liquid side, which is why the temperature jump becomes increasingly negative. The sensitivity of the temperature-jump reversal location to MAC is quantified in Appendix~\ref{app:sensitivity-MAC-loc} for different pressure ratios. Overall, the results demonstrate that reduced-pressure conditions provide a highly effective means of controlling the interfacial transport processes governing sessile-droplet evaporation. These observations provide further confirmation that the sign and magnitude of the temperature discontinuity are governed by the competition between liquid-side and vapor-side heat supply rather than being intrinsic properties of the liquid--vapor interface.

\section{Conclusion}
\label{conclusion}

A kinetic--continuum framework based on the interfacial transport model proposed by Chen~\cite{Chen2022,Chen2024} is implemented for the first time in a multidimensional evaporation problem to investigate sessile-droplet evaporation in its own vapor. The framework couples continuum heat and mass transfer in the liquid and vapor domains with interfacial transport relations derived from the Boltzmann transport equation, enabling the simultaneous prediction of evaporation rates and interfacial temperature, pressure, and density discontinuities. The implementation is first verified against Chen's one-dimensional benchmark solution and then applied to multidimensional droplet configurations under reduced-pressure conditions.

The simulations demonstrate that the sign and magnitude of the interfacial temperature discontinuity are governed by the competition between liquid-side and vapor-side heat supply to the evaporating interface. In the baseline case, negative temperature jumps dominate the interface, while local vapor-side heating is shown to coexist with substrate-driven evaporation near regions of weak local evaporation. The simulations further reveal that positive and negative temperature jumps may coexist at different locations along the same droplet interface, highlighting the intrinsically local nature of interfacial transport. To the best of the authors' knowledge, such local coexistence of opposite-sign interfacial temperature jumps has not been explicitly reported previously for evaporating sessile droplets.Across the sequence of prescribed droplet geometries, the interfacial temperature and temperature-jump distributions evolve significantly as the apex height decreases. The resulting interfacial temperature variations modify the surface-tension gradients and thereby the thermocapillary flow structure within the droplet, leading to a transition from a single circulation cell to multiple Bénard--Marangoni convection cells. The parametric studies further show that increasing substrate temperature strengthens liquid-side heating and promotes negative temperature jumps, whereas increasing far-field vapor temperature enhances vapor-side heating and shifts the interface toward positive temperature jumps. Reduced-pressure conditions intensify evaporation and evaporative cooling, leading to substantially larger negative temperature jumps.

Overall, the results provide a mechanistic explanation for the apparently contradictory positive and negative temperature jumps reported in the literature. Interfacial temperature discontinuities are not intrinsic properties of the liquid--vapor interface, but emerge from the coupled interaction between interfacial transport, evaporative cooling, droplet-scale heat transfer, and the relative contributions of liquid-side and vapor-side heat supply. The present framework therefore provides a physically consistent approach for analyzing evaporation in pure-vapor and reduced-pressure environments and offers new insight into the origins of interfacial temperature discontinuities during phase change.

\section{Acknowledgments}
\label{sec:Acknowledgements}

This project has received funding under the European Union's Horizon Europe research and innovation programme (grant agreement No. 101164610). The authors thank Prof. Gang Chen of the Massachusetts Institute of Technology
for valuable discussions and constructive feedback on the present work.

\pagebreak
\addcontentsline{toc}{section}{References}
\bibliographystyle{unsrt}
\bibliography{References}

\cleardoublepage
\appendix

\renewcommand{\thefigure}{\thesection.\arabic{figure}} \renewcommand{\thetable}{\thesection.\arabic{table}} \renewcommand{\theequation}{\thesection.\arabic{equation}}

\begin{center}
{\Large\bfseries APPENDIX}
\end{center} \vspace{1cm}

\section{Details of Area Correction}
\label{app:area_correction}
\setcounter{figure}{0}
\begin{figure} [H]
    \centering
    \includegraphics[width=0.8\linewidth]{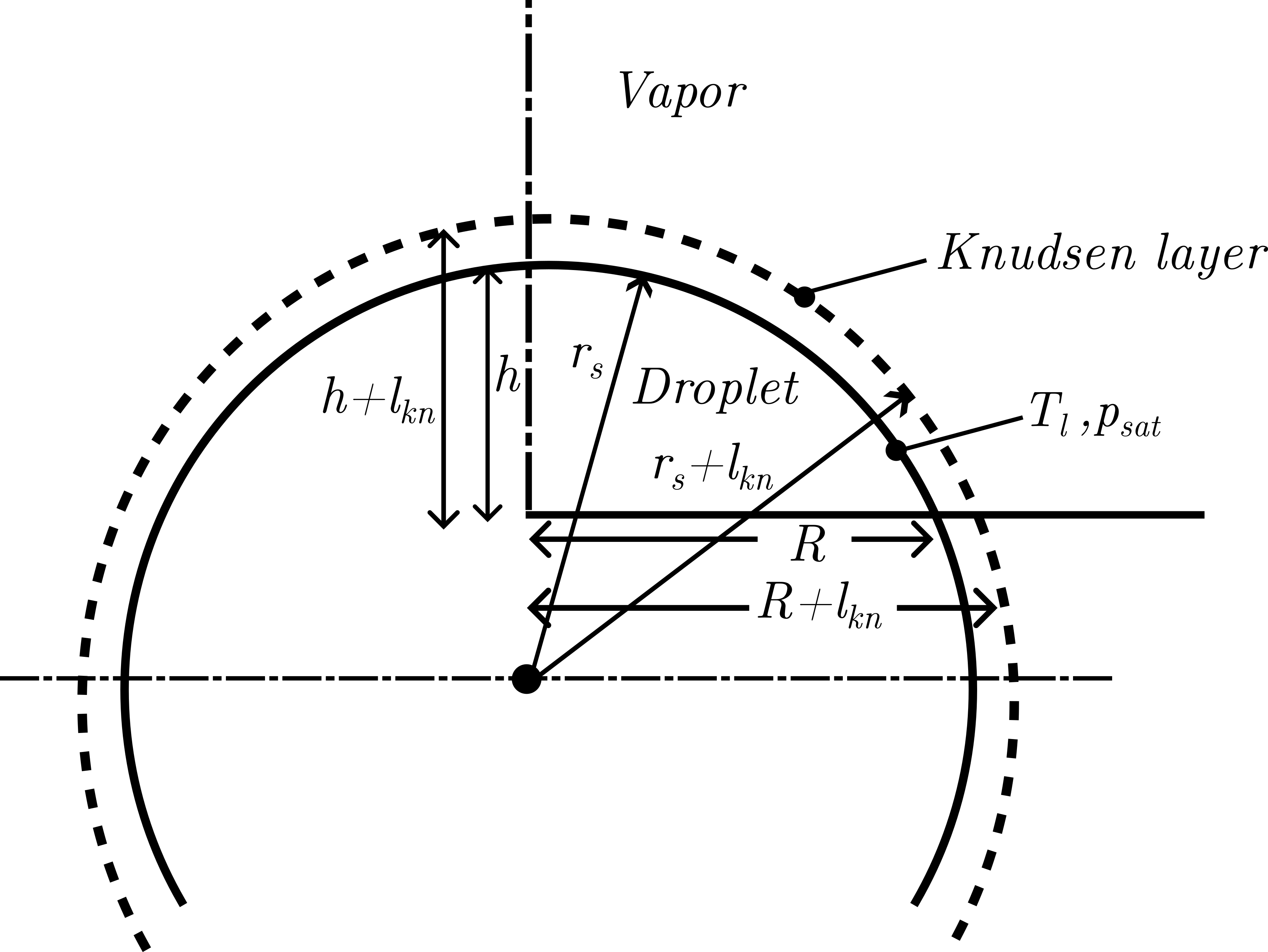}
    \caption{Schematic of the Knudsen-layer thickness at the liquid-vapor interface.}
    \label{fig:Kn}
\end{figure}
The Knudsen layer is a thin non-equilibrium vapor region adjacent to the liquid-vapor interface, with a thickness typically several times the molecular mean free path, defined by Eq.~\ref{eq:kn}~\cite{Gatapova2024}

\begin{equation} 
l_{\mathrm{Kn}} = c_{\mathrm{Kn}}\frac{\mu_v(T_l)\sqrt{2R_sT_l}} {p_{\mathrm{s}}(T_l)},
\label{eq:kn}
\end{equation} 
where $\mu_v(T_l)$ is the vapor-phase dynamic viscosity, $\sqrt{2R_sT_l}$ is the most probable molecular velocity, and $p_{\mathrm{s}}(T_l)$ is the saturation pressure at the liquid interfacial temperature $T_l$. While $c_{\mathrm{Kn}}$ is a scaling factor that accounts for the Knudsen-layer thickness being several times the molecular mean free path, with values typically in the range $1 \leq c_{\mathrm{Kn}} \leq 5$ ~\cite{Bond2004}.

To account for the finite thickness of the Knudsen layer, an area correction factor is introduced. This factor is defined as the ratio of the original spherical-cap surface area to the effective area obtained after incorporating the Knudsen-layer thickness, as illustrated in Fig. ~\ref{fig:Kn}. The definition of area correction factor is given in Eq.~\ref{eq:f}
\begin{equation} f = \frac{r_s h} {(r_s + l_{\mathrm{Kn}})(h + l_{\mathrm{Kn}})},
\label{eq:f} \end{equation}

\noindent where $r_s$ is the radius of curvature of the spherical cap (i.e., the radius of the parent sphere used to generate the sessile droplet), $h$ is the droplet height measured from the substrate to the droplet apex, and $l_{\mathrm{Kn}}$ is the Knudsen-layer thickness. The terms $(r_s+l_{\mathrm{Kn}})$ and $(h+l_{\mathrm{Kn}})$ represent the effective dimensions after accounting for the finite thickness of the Knudsen layer. The correction factor $f$ is applied to the vapor-side interfacial heat flux and the vapor-side velocity boundary condition to account for the modified evaporation area. For the operating conditions considered in the sessile-droplet simulations ($T_w=25\,^\circ\mathrm{C}$ and $\eta=0.9$), the calculated Knudsen-layer thickness remains approximately constant, varying from 6.18~$\mu$m at an apex height of 1.6 mm to 6.06~$\mu$m at an apex height of 0.4 mm. The corresponding values of saturation pressure vary from approximately 2915.90 Pa to 2975.20 Pa. These values indicate that the Knudsen layer remains significantly smaller than the droplet dimensions while still influencing the interfacial transport through the correction factor employed in the present framework.

To quantify the influence of this finite Knudsen-layer thickness on the vapor-side transport, the corresponding correction factor is evaluated for representative droplet geometries. For the baseline case ($T_l \approx 23.57\,^{\circ}\mathrm{C}$, $\mu_v \approx 9.83\times10^{-6}\ \mathrm{Pa\,s}$, and $p_s \approx 2915.90\ \mathrm{Pa}$) with $c_{\mathrm{Kn}}=3.5$, Eq.~\ref{eq:kn} gives $l_{\mathrm{Kn}} \approx 6.18\,\mu\mathrm{m}$. For $h=1.6$ mm ($r_s=(R^2+h^2)/2h=2.75$ mm), Eq.~A.2 gives $f=0.99$. For $h=0.4$ mm ($r_s=8.01$ mm), the corresponding value is $f=0.98$. Therefore, the correction factor alters the vapor-side fluxes by at most approximately 2\% over the range of droplet geometries considered.
\setcounter{figure}{0}
 \section{Mass Accommodation Coefficient Calibration and Sensitivity Analysis} \label{app:MAC_sensitivity} \subsection{Validation of the Representative 
Accommodation Coefficient}\label{app:Ye-validation}  
\begin{figure}[h] \centering \includegraphics[width=0.75\linewidth]{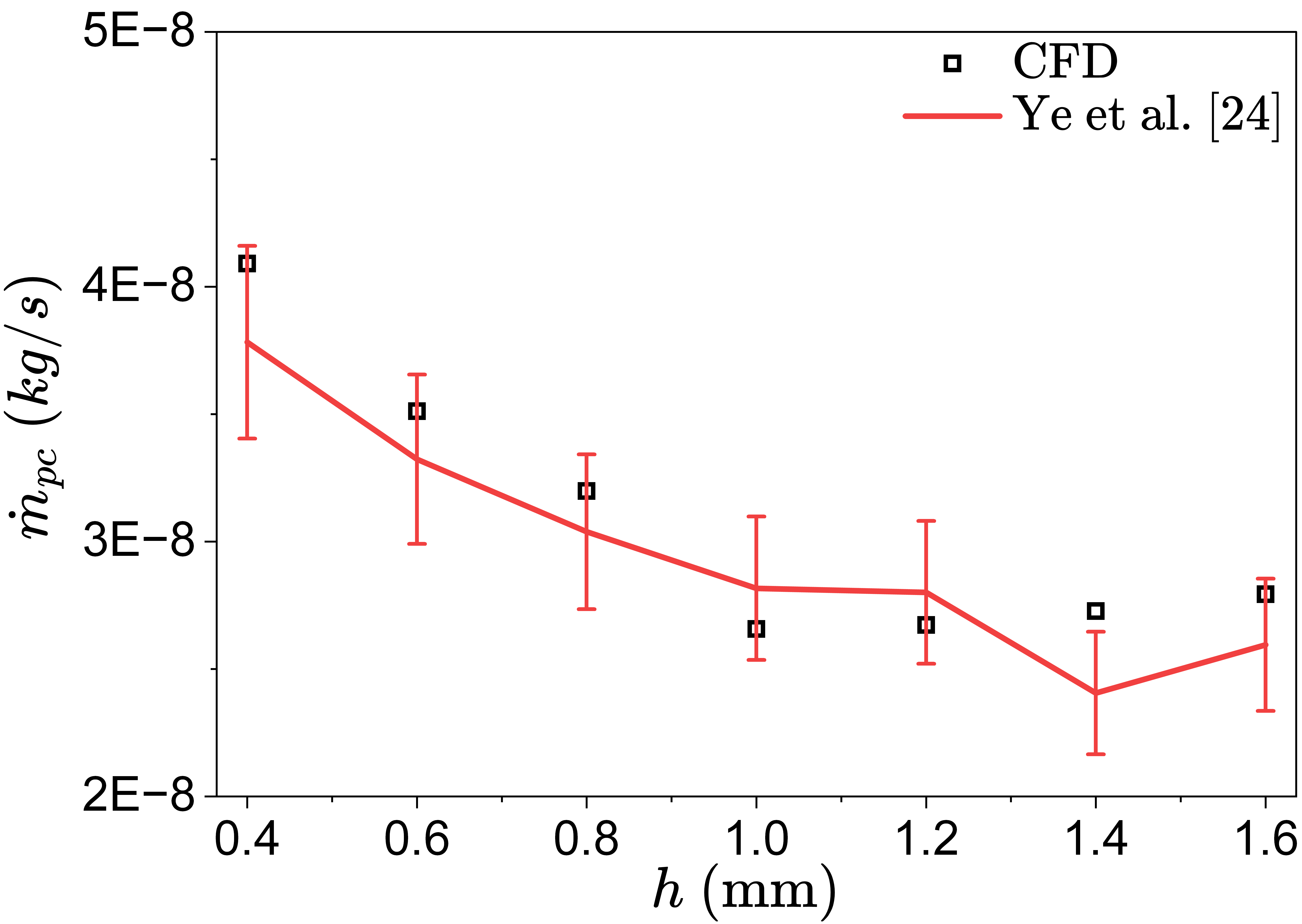} \caption{Comparison of the numerical evaporation mass flow rate predicted using the representative accommodation coefficient (MAC=$0.022$) with the experimental measurements of Ye et al.~\cite{Ye2020} over the investigated range of droplet apex heights. Error bars represent the experimental uncertainty.} \label{fig:MAC_validation_appendix} \end{figure}

Fig.~\ref{fig:MAC_validation_appendix} compares the numerical evaporation mass flow rates obtained using the representative accommodation coefficient (MAC=$0.022$) with the experimental measurements of Ye et al.~\cite{Ye2020} over the investigated range of droplet apex heights for $T_w=25\,^\circ\mathrm{C}$ and $\eta=0.9$. The numerical predictions closely reproduce the experimentally observed trend and generally remain within, or close to, the reported experimental uncertainty of approximately $\pm10\%$. This agreement further supports the selection of MAC=$0.022$ as the representative accommodation coefficient adopted in the subsequent parametric studies.
 \subsection{Sensitivity of Temperature-Jump Predictions to the Mass Accommodation Coefficient}\label{app:sensitivity-MAC} 
\begin{figure}[H] \centering \includegraphics[width=0.8\linewidth]{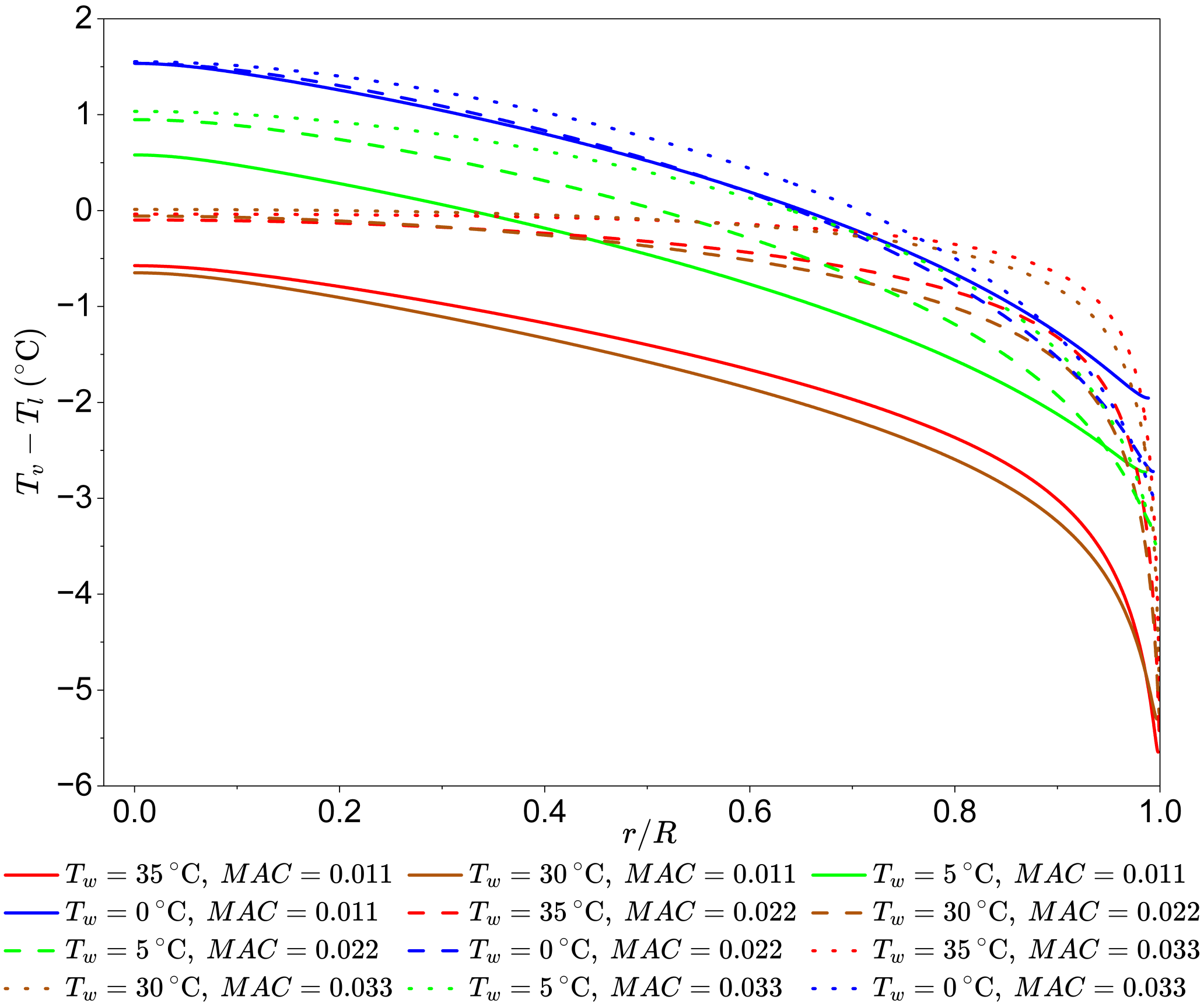} \caption{Sensitivity of the interfacial temperature-jump distribution to the mass accommodation coefficient (MAC=$0.011$, $0.022$, and $0.033$) for the substrate-temperature variation study.} \label{fig:MAC_sensitivity} \end{figure}

 The MAC values of $0.011$, $0.022$, and $0.033$ are considered, corresponding to a $\pm50\%$ variation about the representative value. Fig.~\ref{fig:MAC_sensitivity} shows that variations in $\mathrm{MAC}$ primarily affect the magnitude of the temperature jump, while the overall distribution and the coexistence of positive and negative temperature-jump regions are preserved. The sign-reversal location exhibits a moderate dependence on MAC. For $T_w=5\,^{\circ}\mathrm{C}$, the zero-crossing shifts from approximately $r/R \approx 0.37$ for $\alpha=0.011$ to $r/R \approx 0.60$ for $\alpha=0.033$. Despite this quantitative shift, the qualitative behaviour remains unchanged. In all cases, positive temperature jumps remain confined to the apex region, while negative temperature jumps persist toward the contact-line region. Increasing MAC expands the extent of the positive-temperature-jump region and shifts the sign-reversal location toward the contact line, whereas decreasing MAC produces more negative temperature jumps across the interface. These trends indicate that MAC influences the quantitative details of the temperature-jump distribution but does not alter the underlying mechanism responsible for the temperature-jump reversal. Consequently, the principal conclusions of the present study remain robust with respect to the selected accommodation coefficient.

\subsection{Sensitivity of the Temperature-Jump Reversal Location to the Mass Accommodation Coefficient}\label{app:sensitivity-MAC-loc} 

\begin{figure}[H] \centering \includegraphics[width=0.8\linewidth]{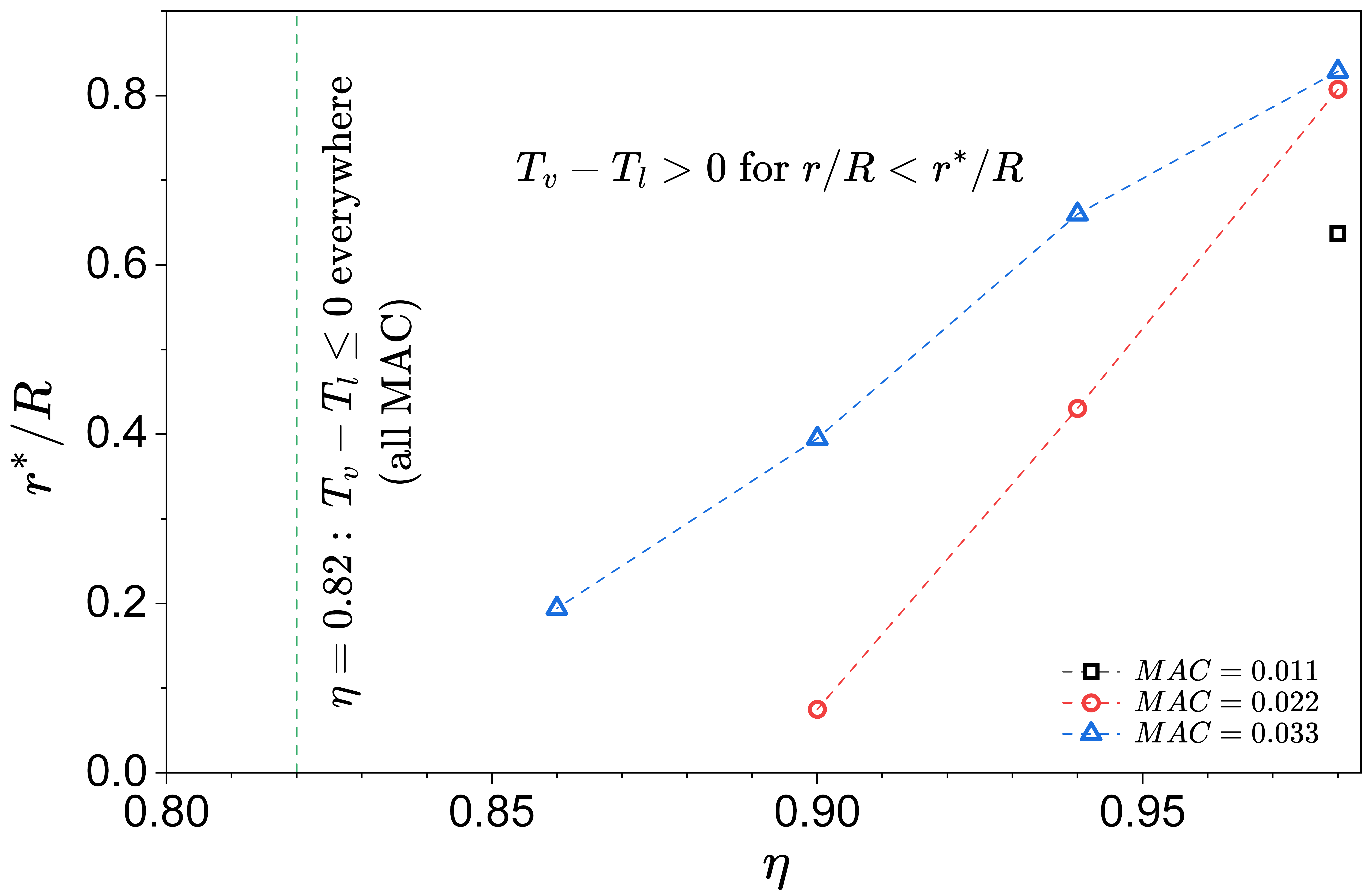} \caption{Sensitivity of radial location of the temperature-jump sign reversal, $r^{*}/R$, for different pressure ratios and MAC values.} \label{fig:location_temperature_jump} \end{figure}

Appendix~\ref{app:sensitivity-MAC} shows that the mass accommodation coefficient (MAC) primarily affects the magnitude of the temperature jump in the substrate-temperature study. To further examine the robustness of the sign-reversal behaviour, the pressure-ratio study of Sec.~\ref{sec:PressureRatio} is repeated using $\alpha=0.011$, 0.022, and 0.033, with $T_w=25\,^{\circ}\mathrm{C}$ and $T_c=26\,^{\circ}\mathrm{C}$. For each case, the radial location of the temperature-jump sign reversal, $r^{*}/R$, is extracted. Here, the temperature jump is positive on the apex side ($r/R<r^{*}/R$) and negative toward the contact line ($r/R>r^{*}/R$). The corresponding results are summarized in Fig.~\ref{fig:location_temperature_jump}. 

Three features are common to all MAC values. First, a positive-temperature-jump region always appears near saturation ($\eta=0.98$), and it is consistently located near the apex, where local evaporation is weakest. Second, decreasing $\eta$ moves the sign-reversal location progressively toward the apex until the positive-temperature-jump region disappears. Third, the temperature jump remains negative over the entire interface for all MAC values at $\eta=0.82$. These observations indicate that the mechanism identified in the main text is robust with respect to MAC: positive temperature jumps occur where vapor-side heating outweighs evaporative cooling, while stronger evaporation suppresses them. 

The reversal location itself, however, depends quantitatively on MAC. At $\eta=0.98$, $r^{*}/R$ increases from 0.637 to 0.829 as $\alpha$ increases from 0.011 to 0.033. The lowest pressure ratio at which a positive-temperature-jump region persists also decreases with increasing MAC. Specifically, it lies between $\eta=0.94$ and 0.98 for $\alpha=0.011$, between $\eta=0.86$ and 0.90 for $\alpha=0.022$, and between $\eta=0.82$ and 0.86 for $\alpha=0.033$. A larger MAC therefore increases the extent of the positive-temperature-jump region and allows it to persist farther from saturation. This trend is consistent with Fig.~\ref{fig:MAC_sensitivity}, where lower MAC values produce more negative temperature jumps. A plausible explanation is that a lower MAC increases the interfacial kinetic resistance. Consequently, a larger departure from local thermodynamic equilibrium is required to sustain the phase-change rate imposed by the liquid-side heat supply, shifting the temperature jump toward more negative values. In addition, the evaporative energy-transfer (EET) contribution decreases with decreasing MAC through the factor $\frac{2\alpha}{2-\alpha}$. As a result, a larger temperature difference is required to transfer the same amount of energy across the interface, which further promotes more negative temperature jumps. Overall, the qualitative conclusions are insensitive to MAC: positive and negative temperature jumps coexist near saturation, the positive-temperature-jump region remains confined to the apex region, and it disappears as $\eta$ decreases. The exact location of the sign reversal and the threshold pressure ratio at which it vanishes should, however, be regarded as MAC-dependent quantities.

\section{Interfacial Heat Flux Budgets for Parametric Studies}
\label{app:heat_budgets}
\setcounter{figure}{0}
\setcounter{table}{0}

To provide quantitative support for the physical interpretations presented in Secs.~\ref{sec:Substrate Temperature} and \ref{sec:PressureRatio}, the area-averaged interfacial heat flux components are summarized in Tables~\ref{tab:Tw_budget}--\ref{tab:eta_budget}. The reported quantities correspond to the same heat flux components introduced in Eqs.~\ref{1n} and \ref{10} and discussed for the baseline case in Table~\ref{tab:heat_budget}.

Table~\ref{tab:Tw_budget} summarizes the heat flux budgets for the substrate-temperature sweep. The results show that increasing substrate temperature primarily strengthens the liquid-side conductive heat supply, resulting in corresponding increases in the phase-change heat flux and the additional interfacial transport terms. In contrast, the vapor-side conductive contribution remains relatively insensitive to substrate temperature.

\begin{table}[H] \centering \caption{Area-averaged interfacial heat flux components as a function of wall temperature $T_w$ at $\eta=0.9$. All fluxes are reported in W\,m$^{-2}$, and $T_w$ is given in $^\circ$C.} \label{tab:Tw_budget} \begin{tabular}{cccccccc} \toprule $T_w$ & $\overline{\dot q_l^{\,\mathrm{cond}}}$ & $\overline{\dot q_{pc}}$ & $\overline{\dot q_{rad}}$ & $\overline{\dot q_i^{\mathrm{KTE}}}$ & $\overline{\dot q_i^{\mathrm{EET}}}$ & $\overline{\dot q_v^{\mathrm{bulk}}}$ & $\overline{\dot q_v^{\mathrm{cond}}}$ \\ \midrule 35 & 2665 & 2168 & 44 & 269 & 184 & 551 & -98 \\ 30 & 2398 & 1990 & 14 & 242 & 152 & 493 & -100 \\ 25 & 2135 & 1813 & -14 & 215 & 121 & 438 & -101 \\ 20 & 1880 & 1638 & -42 & 190 & 93 & 385 & -101 \\ 15 & 1634 & 1467 & -67 & 167 & 68 & 336 & -101 \\ 10 & 1401 & 1302 & -92 & 145 & 46 & 290 & -99 \\ 5 & 1181 & 1144 & -115 & 124 & 28 & 247 & -95 \\ 0 & 980 & 998 & -137 & 106 & 14 & 209 & -90 \\ \bottomrule \end{tabular} \end{table}

Table~\ref{tab:Tv_budget} presents the corresponding heat flux budgets for the far-field vapor-temperature sweep. Unlike the substrate-temperature study, the liquid-side conductive heat flux remains nearly unchanged, while the vapor-side conductive contribution and the interfacial transport terms exhibit a stronger dependence on vapor temperature. These trends provide quantitative support for the increasing influence of vapor-side heating discussed in Sec.~\ref{sec:Substrate Temperature}.

\begin{table}[H] \centering \caption{Area-averaged interfacial heat flux components as a function of chamber temperature $T_c$ at $\eta=0.9$. All fluxes are reported in W\,m$^{-2}$, and $T_c$ is given in $^\circ$C.} \label{tab:Tv_budget} \begin{tabular}{cccccccc} \toprule $T_c$ & $\overline{\dot q_l^{\,\mathrm{cond}}}$ & $\overline{\dot q_{pc}}$ & $\overline{\dot q_{rad}}$ & $\overline{\dot q_i^{\mathrm{KTE}}}$ & $\overline{\dot q_i^{\mathrm{EET}}}$ & $\overline{\dot q_v^{\mathrm{bulk}}}$ & $\overline{\dot q_v^{\mathrm{cond}}}$ \\ \midrule 35 & 2132 & 1866 & -69 & 222 & 114 & 451 & -115 \\ 30 & 2134 & 1836 & -38 & 218 & 118 & 443 & -107 \\ 25 & 2135 & 1807 & -9 & 215 & 122 & 436 & -99 \\ 20 & 2137 & 1779 & 20 & 212 & 126 & 430 & -92 \\ 15 & 2137 & 1753 & 46 & 208 & 130 & 423 & -85 \\ 10 & 2138 & 1727 & 72 & 205 & 134 & 417 & -77 \\ 5 & 2139 & 1703 & 96 & 202 & 138 & 411 & -70 \\ 0 & 2139 & 1679 & 119 & 200 & 142 & 405 & -63 \\ \bottomrule \end{tabular} \end{table}

Table~\ref{tab:eta_budget} summarizes the heat flux budgets for the reduced-pressure study. As the pressure ratio decreases, substantial increases are observed in the phase-change heat flux, bulk-vapor transport term, and interfacial transport contributions. These results confirm that reduced-pressure conditions intensify evaporation and evaporative cooling, thereby promoting increasingly negative temperature jumps.

\begin{table}[H] \centering \caption{Area-averaged interfacial heat flux components as a function of pressure ratio $\eta$. All fluxes are reported in W\,m$^{-2}$.} \label{tab:eta_budget} \begin{tabular}{cccccccc} \toprule $\eta$ & $\overline{\dot q_{l}^{\mathrm{cond}}}$ & $\overline{\dot q_{pc}}$ & $\overline{\dot q_{rad}}$ & $\overline{\dot q_{i}^{\mathrm{KTE}}}$ & $\overline{\dot q_{i}^{\mathrm{EET}}}$ & $\overline{\dot q_{v}^{\mathrm{bulk}}}$ & $\overline{\dot q_{v}^{\mathrm{cond}}}$ \\ \midrule 0.98 & 218 & 194 & -8 & 23 & 8 & 48 & -16 \\ 0.94 & 1039 & 889 & -11 & 106 & 55 & 217 & -56 \\ 0.90 & 2135 & 1813 & -14 & 215 & 121 & 438 & -101 \\ 0.86 & 3426 & 2898 & -18 & 344 & 201 & 693 & -148 \\ 0.82 & 4876 & 4119 & -21 & 487 & 290 & 975 & -197 \\ \bottomrule \end{tabular} \end{table}

\section{Local Distributions of Interfacial Heat Flux Components} \label{app:heat_flux} 
\begin{figure}[htbp]
    \centering
    \includegraphics[width=0.75\textwidth]{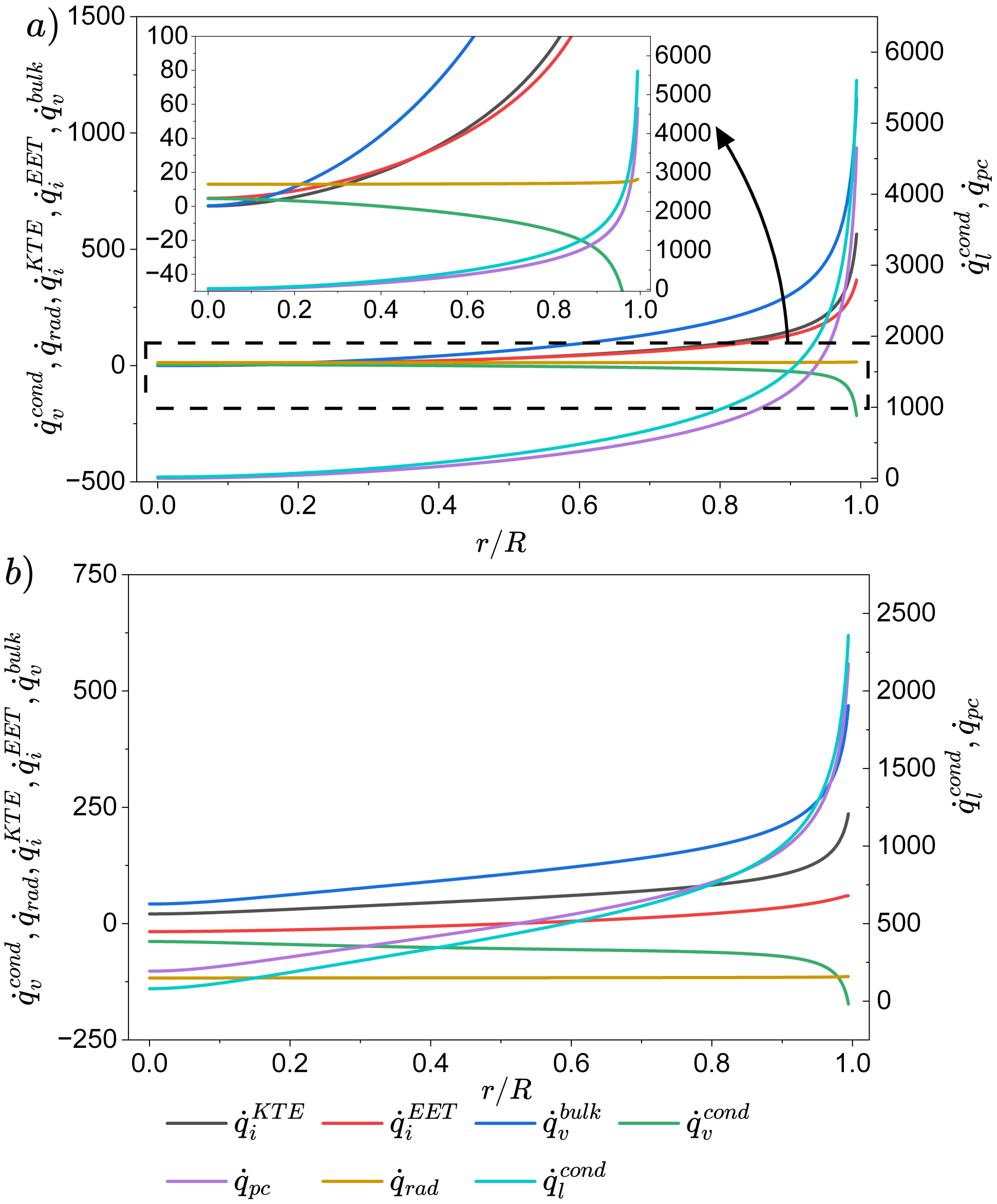}
    \caption{Local distribution of the interfacial heat flux components along the liquid--vapor
    interface for a hemispherical droplet with contact radius 2.5~mm at $\eta = 0.9$,
    $T_c = 26\,^\circ$C, and MAC $= 0.022$: a) $T_w = 30\,^\circ$C and b) $T_w = 5\,^\circ$C.
    $\dot{q}_l^{\mathrm{cond}}$ and $\dot{q}_{pc}$ are plotted on the right axis and all other components on
    the left axis. The inset in a) enlarges the region within the dashed rectangle. All fluxes are in
    W\,m$^{-2}$ and follow the sign convention of Fig.~\ref{fig:chen}.}
    \label{fig:local_flux}
\end{figure}

 To complement the area-averaged budgets presented in Table~\ref{tab:heat_budget} and Tables~\ref{tab:Tw_budget}--~\ref{tab:eta_budget}, the local
distributions of all heat flux components in Eqs.~\ref{1n} and~\ref{10} are extracted along the liquid-vapor interface 
for two cases of the substrate-temperature study (Sec.~\ref{sec:Substrate Temperature}), as shown in Figure~\ref{fig:local_flux}: $T_w = 30\,^\circ$C, where the temperature
jump is negative everywhere, and $T_w = 5\,^\circ$C, where positive and negative jumps coexist
(Fig.~\ref{fig:Tw}a), with $\eta = 0.9$, $T_c = 26\,^\circ$C, and MAC $= 0.022$. Two
local diagnostics are used: since $\dot{q}_i^{\mathrm{EET}} \propto (T_l - T_v)$, its sign is opposite to
that of the local temperature jump, while a comparison of $\dot{q}_l^{\mathrm{cond}}$ with $\dot{q}_{pc}$
shows whether liquid-side conduction alone can sustain local phase change. For $T_w = 30\,^\circ$C
(Fig.~\ref{fig:local_flux}a), $\dot{q}_l^{\mathrm{cond}}$ exceeds $\dot{q}_{pc}$ along the entire interface,
both rising sharply toward the contact line (approximately 5600 and 4650~W\,m$^{-2}$, respectively),
and $\dot{q}_i^{\mathrm{EET}}$ remains positive everywhere, confirming $T_l > T_v$ over the whole interface.
Although $\dot{q}_v^{\mathrm{cond}}$ becomes negative for $r/R \gtrsim 0.3$, reaching approximately
$-210$~W\,m$^{-2}$ at the contact line, this vapor-side contribution is more than an order of magnitude
smaller than $\dot{q}_l^{\mathrm{cond}}$, so the interface remains entirely liquid side dominated.

For $T_w = 5\,^\circ$C (Fig.~\ref{fig:local_flux}b), the weaker liquid-side supply produces two crossovers absent at $T_w = 30\,^\circ$C. First, $\dot{q}_l^{\mathrm{cond}}$ falls below $\dot{q}_{pc}$ for $r/R \lesssim 0.8$ (approximately 80 versus 190~W\,m$^{-2}$ at the apex), so liquid conduction alone cannot sustain phase change there; the deficit is supplied by radiative absorption ($\dot{q}_{rad} \approx -118$~W\,m$^{-2}$) and by the vapor side, where $\dot{q}_v^{\mathrm{cond}}$ remains negative along the whole interface. Second, $\dot{q}_i^{\mathrm{EET}}$ is negative for $r/R \lesssim 0.6$, indicating $T_v > T_l$ and energy transfer from the vapor toward the liquid, and becomes positive beyond this point, reaching approximately $60$~W\,m$^{-2}$ at the contact line. This sign change coincides with the transition from positive to negative temperature jumps in Fig.~\ref{fig:Tw}a. Notably, $\dot{q}_v^{\mathrm{cond}}$ is strongly negative near the contact line in both cases, yet the jump stays negative there, showing that the sign is governed not by vapor-side conduction alone but by the local balance between liquid-side supply and phase-change demand. Hence, at low substrate temperature, the apex behaves as a thick film with significant vapor-side heating and the contact line as a thin film dominated by liquid-side heating, consistent with Sec.~\ref{app:temperature_analysis}. These distributions provide direct quantitative evidence for the coexistence of positive and negative temperature jumps along a single evaporating interface, thereby confirming the local heat flux mechanisms responsible for the observed behavior.
\end{document}